\documentclass[11pt]{article}

\usepackage[margin=1in]{geometry}
\usepackage{times}
\usepackage[round]{natbib}

\usepackage{amsmath}
\usepackage{amssymb}
\usepackage{graphicx}
\usepackage{braket}
\usepackage{bm}
\usepackage{hyperref}
\usepackage{url}
\usepackage{booktabs}
\usepackage{multirow}
\usepackage{xcolor}
\usepackage{xspace}

\newcommand{\svdata}{\textsc{QM7-StateVec-30k}\xspace}
\newcommand{\dmrgdata}{\textsc{QM7-MPS-7k}\xspace}
\newcommand{\dmrgtest}{\textsc{QM9-MPS-100}\xspace}

\newcounter{todocounter}

\title{Overlapotron: Zero-Shot Molecular\\ Transfer for Quantum State Preparation}

\author{Kouhei Nakaji, Alex Zook, J\'{e}r\^{o}me F. Gonthier, Al\'{a}n Aspuru-Guzik \\
NVIDIA Corporation, Santa Clara, CA, USA}
\date{}

\begin{document}

\maketitle

\begin{abstract}
Fault-tolerant quantum algorithms for chemistry need an initial state with high overlap with the target state. Current methods build that state for one molecule at a time, from a classical solution of that same molecule or from a per-molecule quantum optimization.
In this paper, we propose Overlapotron, a model that predicts the initial-state preparation circuit of an unseen molecule from the molecule alone, with no target state and no per-molecule optimization at test time.
An equivariant molecular-orbital encoder feeds heads whose output size follows the molecule while the learned weights stay fixed.
We show transfer in two regimes.
On exact state-vector targets, the heads emit unitary coupled cluster with singles and doubles (UCCSD) and coupled exchange operator (CEO) circuits.
On density matrix renormalization group (DMRG) matrix product state (MPS) targets computed at a fixed bond dimension, we introduce the brickwall family, whose overlap with an MPS contracts as a tensor network, so training scales past the state-vector limit.
One brickwall model trained on 25,877 QM7 states of at most 88 qubits transfers to QM9 targets of 90 to 112 qubits.
Its predicted circuits exceed the overlap of a target-aware non-variational benchmark that compiles each target state directly, at $84\%$ of its T count and $19\%$ of its T depth.
On held-out hydrogen chains of 68 to 100 qubits, the margin over the benchmark averages $5\times$ and grows to $8\times$ on the longest chain.
Two new datasets of 30,000 CASCI state vectors and 7,165 DMRG matrix product states, with a 25,877-state geometry sweep, support the training.

\end{abstract}

\section{Introduction}

\begin{figure}[!t]
    \centering
    \includegraphics[width=\linewidth]{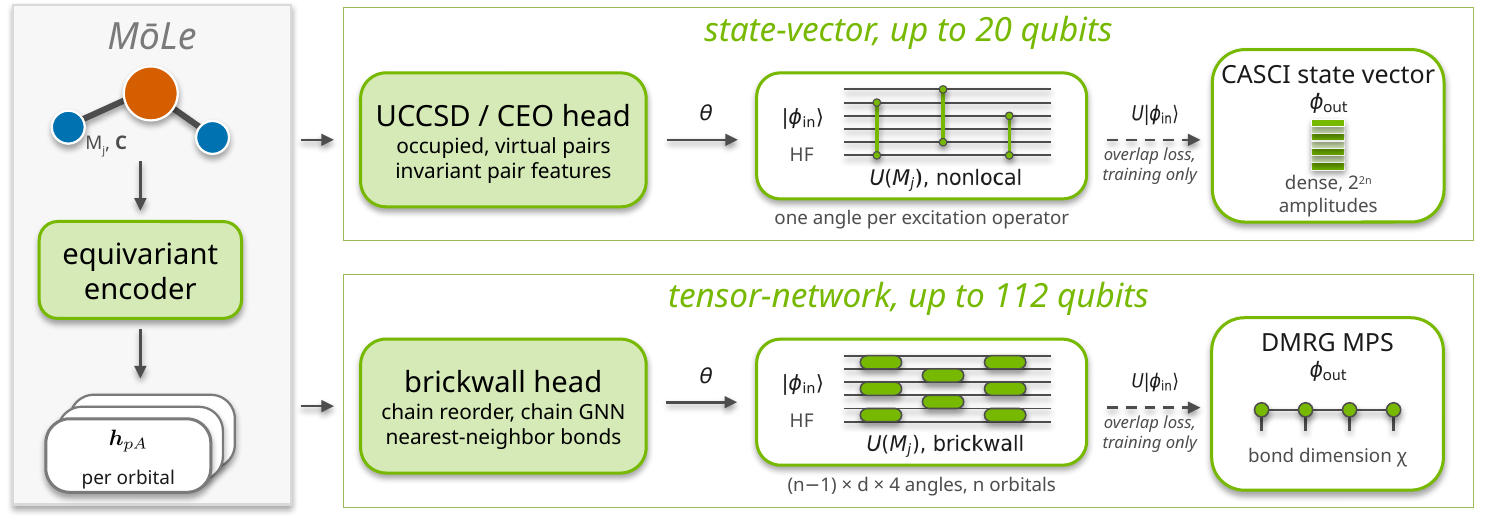}

    \vspace{0.4em}
    \includegraphics[width=\linewidth]{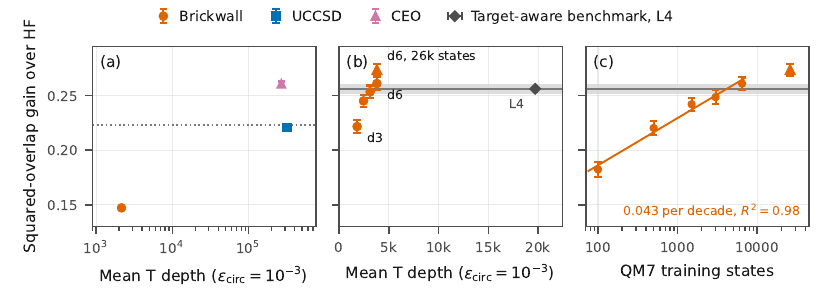}
    \caption{\textbf{Overview of Overlapotron.} \emph{Top:} an equivariant molecular-orbital encoder (M\=oLe) maps a molecule to orbital embeddings. A head for each circuit family predicts the circuit angles $\theta$. The circuit $U(M)$ acts on the Hartree--Fock (HF) state. Target states enter only the training loss, so a test molecule needs no target. \emph{Bottom:} gain in squared overlap over HF (Sec.~\ref{sec:problem}) against T depth, the number of sequential layers of T gates (a proxy for runtime), at a synthesis budget $\epsilon_{\mathrm{circ}}$ per circuit. (a) QM7 validation molecules, 16--20 qubits. The brickwall has depth four, and the dotted line is the benchmark. (b) QM9 test molecules, 90--112 qubits, each larger than every training molecule, for depths three (d3) to six (d6). (c) The depth-six brickwall on QM9 against the number of QM7 training states, with a logarithmic fit to the circles. The gray benchmark compiles each test molecule's target state directly at four layers (L4) \citep{ran2020mps}. Error bars are one standard error over molecules. The orange triangle is the depth-six brickwall trained on all 25,877 QM7 training states, and in (b) it has the same T depth as the d6 circle. Appendix~\ref{app:resources} gives the cost model.}

    \label{fig:overview}
\end{figure}

Fault-tolerant quantum computing promises large speedups over classical methods for many-body problems.
Quantum chemistry is a central application, with relevance to solid-state physics, drug discovery, and materials science.
The focus of quantum chemistry is to obtain the molecular wavefunction, which completely characterizes the molecule. 
Fault-tolerant quantum algorithms for this wavefunction need an initial state, which a suitable quantum circuit prepares.
That initial state needs a high overlap with the target state~\citep{aspuru2005simulated,whitfield2011simulation,tubman2018postponing,fomichev2024initial}.
The overlap of simple initial states decays exponentially with system size, which adds an exponential overhead to the algorithm~\citep{lee2023evaluating}.
Quantum advantage is contested at molecular active spaces (subsets of orbitals treated on the quantum computer) of 70 to 200 qubits~\citep{legeza2026hunting}, so state preparation must scale to more than 100 qubits.

Many classical and quantum methods address initial-state preparation, but all of them treat one system at a time or have a high classical or quantum cost~\citep{tubman2018postponing, fomichev2024initial, rupprecht2026sparse, sugisaki2022adiabatic}.
Machine learning methods so far have been limited to initial-state candidates for one molecule~\citep{nakaji2024gqe}, circuit parameters for geometries of a single molecule~\citep{koziell-pipe2026learning}, or hydrogen systems only up to 24 qubits~\citep{bincoletto2025transferable}.

We introduce Overlapotron, a machine learning model that generates initial-state preparation circuits across molecules and their geometries, for systems up to 112 qubits.
Overlapotron uses the equivariant encoder of Molecular Orbital Learning (M\=oLe)~\citep{thiede2026mole} to predict quantum circuits.
To train the model, we create two large, chemically diverse datasets of molecules and geometries paired with classically computed target states.
We use two methods to compute the target states: complete active space configuration interaction (CASCI), which is exact, and the density matrix renormalization group (DMRG), which is approximate but scales to large systems.
DMRG returns the state in a compressed tensor-network form, a matrix product state (MPS).

Molecules differ in atom order and orientation, and larger molecules need circuits with more angles.
We therefore design heads whose output is invariant to atom order and rotation, and whose output size follows the molecule while the number of learned parameters stays fixed.
The heads emit circuit angles that are used directly, with no further classical optimization (Sec.~\ref{sec:heads}).
For the exact CASCI targets, the heads emit two circuit families from the literature, unitary coupled cluster with singles and doubles (UCCSD)~\citep{romero2018ucc} and coupled exchange operators (CEO)~\citep{ramoa2025ceo}.
For the DMRG targets, we introduce the brickwall family, whose overlap with an MPS target is computed on a classical computer at a cost polynomial in system size, so we compute the overlap at every size we study, up to 112 qubits.

The heads produce circuits with substantial overlap gains over Hartree--Fock (Sec.~\ref{sec:problem}) in both regimes.
On the DMRG targets, the brickwall circuits also outperform a target-aware non-variational benchmark, the sequential disentangler of \citet{ran2020mps}, which compiles each circuit from the target state itself, information that is not available at deployment.
The brickwall circuits do so at a fraction of the benchmark's T count and T depth, the numbers of T gates and of their sequential layers, the two standard cost measures for fault-tolerant circuits (App.~\ref{app:resources}).
We transfer to 112 qubits, where prior transferable circuit-parameter prediction reached 24 qubits.
Our hydrogen-chain study extrapolates to unseen chain lengths, and the zero-shot overlap grows with the logarithm of the training-set size.

Our contributions are:
\begin{itemize}
\item \textbf{Zero-shot circuit prediction problem.} We cast transferable state preparation as the prediction of molecule-sized Ansatz parameters (Sec.~\ref{sec:problem}) from the molecule alone, with no target state and no per-molecule optimization at test time. Overlapotron, an equivariant molecular encoder with invariant, size-independent heads, provides a solution. One model trained on QM7 molecules of at most 88 qubits transfers to QM9 molecules of 90 to 112 qubits, where prior transferable methods reached 24 qubits.
\item \textbf{Brickwall Ansatz.} We introduce a circuit family (Sec.~\ref{sec:brickwall_ansatz}) whose angles are predicted along the chain of the target matrix product state, so the training loss contracts as a tensor network and training scales past the state-vector limit of about 20 qubits. On 100 QM9 molecules, its predicted circuits exceed the overlap of the target-aware non-variational disentangler of \citet{ran2020mps}, which compiles each target state directly, at $84\%$ of its T count and $19\%$ of its T depth. On held-out hydrogen chains of 68 to 100 qubits, up to more than twice the longest training length, the margin grows from $3.9\times$ to $8.2\times$. Ablations attribute most of the gain to this new head rather than to the inherited M\=oLe components (App.~\ref{app:readout_ablation}).
\item \textbf{Two datasets of multireference target states.} \svdata and \dmrgdata pair 30,000 CASCI state vectors and 7,165 DMRG matrix product states with QM7 geometries stretched to increase multireference character, under one uniform active-space construction. A sweep of 25,877 geometries of the same molecules trains the strongest model. Zero-shot overlap grows with the logarithm of the training-set size and has not saturated at the size of QM7.
\end{itemize}

\section{Related work}
\label{sec:related}

Quantum phase estimation has a success probability proportional to the squared overlap with the target state (Sec.~\ref{sec:problem})~\citep{kitaev1995qpe,aspuru2005simulated,whitfield2011simulation}, and projector or Monte Carlo methods also benefit from high-quality trial states~\citep{zhang2003afqmc}.
The Hartree--Fock (HF) states many algorithms start from are cheap to prepare both classically and on a quantum computer, but often have poor overlap in correlated regimes~\citep{tubman2018postponing, lee2023evaluating, fomichev2024initial}.

Existing approaches broadly fall into one of two categories.
The first is to calculate an approximation on a classical (non-quantum) computer and then prepare that state on a quantum computer~\citep{greene-diniz2026quantum, rupprecht2026sparse}.
Classical approximations include selected configuration interaction methods~\citep{tubman2018postponing}, spin-coupled initial states~\citep{marti-dafcik2025spin}, and DMRG~\citep{white1992dmrg, chan2002dmrg, sharma2012spinadapted}, with orbital optimization~\citep{ollitrault2024enhancing} or refinement on a quantum computer also possible~\citep{fomichev2024initial, rupprecht2026faster}.
The second is to optimize directly on a quantum computer.
These methods include adiabatic state preparation techniques~\citep{farhi2000adiabatic,aharonov2007adiabatic, aspuru2005simulated, sugisaki2022adiabatic} and the Variational Quantum Eigensolver (VQE)~\citep{peruzzo2014vqe}.
To date, these methods need substantial quantum resources, for the preparation itself or for its optimization.

Recent machine learning methods address these limitations by training a model to produce quantum circuits, which amortizes the cost of the optimization process.
Some generate quantum circuits for a single molecule and geometry.
The Generative Quantum Eigensolver (GQE) and its extensions train a generative model to produce a circuit for a given molecule and so shift the optimization problem from the quantum circuit parameters to the generative model parameters, which are generally better behaved~\citep{nakaji2024gqe, keithley2026auger, kemmoku2026generative}.
Other methods learn to generate the circuit structure and optimize the circuit parameters in a classical post-processing step~\citep{ostaszewski2021reinforcement, patel2024curriculum, kundu2026reinforcement, zhang2021neural, li2025quantum}, or generate the circuit structure and parameters jointly~\citep{vahedi2026graph, chen2026automated}.
More recent work generates quantum circuit parameters at different geometries for a single molecule~\citep{tao2022exploring,mesman2024nn-ae-vqe,zou2025generative}, or circuit structure and parameters jointly~\citep{krumtunger2025reinforcement}.
GQE has been shown to transfer to different geometries for a single molecule~\citep{koziell-pipe2026learning}.
\citet{bincoletto2025transferable} demonstrated transfer across hydrogen systems, reaching H$_{12}$ in a 24-qubit minimal-basis representation.
Unlike prior work, we demonstrate chemically diverse transfer, direct overlap optimization, and transfer to active spaces of more than 100 qubits. 
Our model builds on molecular representations designed for cross-molecule transfer~\citep{behler2007nn,bartok2010gap,batzner2022nequip,thiede2026mole}.

\section{Background}

\subsection{Problem setting}
\label{sec:problem}

An \textit{Ansatz} prescribes which gates act on which qubits in which order, together with the parameters that modulate them, and we fix it. A molecular instance $M_j$ specifies the geometry, atom types, atom-centered orbital basis set, active-space selection, and molecular orbitals that define an electronic-structure problem. The molecular orbitals represent sites that the electrons can occupy. From this information, we construct the model input described in Sec.~\ref{sec:input}. The learning problem is to train a parametrized predictor that takes $M_j$ as input and outputs the circuit parameters that, together with the fixed Ansatz, fully specify a quantum circuit $U(M_j)$. The molecule determines the size of the circuit specification, because larger active spaces mean more orbital sites, more allowed gates or bonds, and larger parameter tensors to predict.

The circuit is applied to an initial state, in our case the Hartree--Fock state $\ket{\phi_{\mathrm{in}}(M_j)}$, which solves the electronic-structure problem when electron--electron interactions are approximated by their mean field. The Hartree--Fock state is easy to prepare in a quantum circuit, with a single gate per qubit occupied by an electron. For training and evaluation, we also define a target state $\ket{\phi_{\mathrm{out}}(M_j)}$, which may be represented either as a dense state vector or as a matrix product state, depending on the supervision regime (see Sec.~\ref{sec:supervision}).

The primary metric is the squared overlap
\begin{equation}
\mathcal{O}_{\theta}(M_j)
=
\left|
\braket{
\phi_{\mathrm{out}}(M_j)
|
U(M_j)
|
\phi_{\mathrm{in}}(M_j)
}
\right|^2.
\label{eq:overlap}
\end{equation}

Training minimizes an overlap loss such as $1-\mathcal{O}_{\theta}(M_j)$ over a dataset $D_{\mathrm{train}}$ by gradient descent through a differentiable overlap estimator, so every training molecule needs a target representation.  In the zero-shot setting, the trained predictor is evaluated on a different dataset $D_{\mathrm{test}}$ without per-molecule circuit optimization, and the generated state $U(M_j)\ket{\phi_{\mathrm{in}}(M_j)}$ serves as the initial state of a downstream quantum algorithm.  The intended use is a $D_{\mathrm{test}}$ whose target states are classically intractable, so the predictor must generate each circuit without its target.  Our experiments stay where the target can still be computed, because the overlap metric requires it.

As a reference, we report the overlap with no circuit applied, $\left|\braket{\phi_{\mathrm{out}}(M_j)|\phi_{\mathrm{in}}(M_j)}\right|^2$, the value of Hartree--Fock preparation alone. The \emph{gain over Hartree--Fock} is $\mathcal{O}_{\theta}(M_j)$ minus this value.

\subsection{Model input}
\label{sec:input}
As the model input $M_j$, we use the same input representation as M\=oLe \citep{thiede2026mole}. Given a molecular geometry $\{\mathbf{R}_A\}$, we generate molecular orbitals (MOs) $\psi_p$, localize the occupied and virtual ones within their respective subspaces \citep{boys1960localization,pipek1989localization, knizia2013intrinsic}, and feed the model their coefficients $C_{pA,k\ell m}$ in an atom-centered atomic-orbital basis together with $\{\mathbf{R}_A\}$ and atom types.
Here $p$ indexes the MO, $A$ indexes atoms, and $k,\ell,m$ label the radial shell and angular-momentum channel of the atomic basis, zero-padded across atom types to a common channel set per $\ell$. Apps.~\ref{app:input} and~\ref{app:data} give the expansion, the padding convention, and the active-space and MO generation.

We regard the padded input as a collection of molecular graphs, one per MO, $N$ in total. Nodes are atoms, node $A$ carries $C^{\mathrm{padded}}_{pA,k\ell m}$ together with an atom-type attribute, and edges carry the interatomic distance $d_{AB}=|\mathbf{R}_B-\mathbf{R}_A|$ and direction $\mathbf{R}_B-\mathbf{R}_A$.  This input is not tied to a fixed number of atoms. A larger molecule contributes more atomic nodes and more MO graphs, while the local feature channels remain fixed after padding.  We therefore formulate molecule-to-molecule transfer as applying shared graph-based operations to variable-size molecular inputs.

M\=oLe uses an equivariant encoder to construct molecular-orbital representations and task-specific heads to read out coupled-cluster amplitudes \citep{thiede2026mole}.  Overlapotron reuses this encoder, which takes the molecular input and outputs embeddings $\{\mathbf{h}_{pA}(M)\}_{p,A}$, 
where $\mathbf{h}_{pA}$ is the embedding of orbital $p$ on atom $A$.  The encoder is size-independent. Its layers mix orbitals at every atom by attention and atoms within every orbital by equivariant MACE message passing~\citep{batatia2022mace}, and it gives a set of embeddings rather than a flattened molecule vector.  App.~\ref{app:mole} describes it in full.

\subsection{Supervision representations}
\label{sec:supervision}

We use two supervision regimes that differ in how the target $\ket{\phi_{\mathrm{out}}(M_j)}$, a superposition of electron configurations, is represented.

\paragraph{Tensor-network supervision.}
In the tensor-network regime, the $2^{2N}$-dimensional state vector is written as a chain of $N$ site tensors, one per spatial orbital, each with a four-valued occupation index: empty, spin up, spin down, or both.  An exact representation needs bonds of exponential dimension.  DMRG truncates them at a maximum bond dimension $\chi$, which sets both accuracy and cost, and never forms the full vector.  We fix the particle number and total spin by optimizing in a spin-adapted $SU(2)$ representation and then convert to the occupation form~\citep{white1992dmrg,chan2002dmrg,sharma2012spinadapted}.  The cost scales as $N\chi^3$, so the hundred-qubit benchmark is feasible.

\paragraph{State-vector supervision.}
In the state-vector regime, $\ket{\phi_{\mathrm{out}}(M_j)}$ is the CASCI ground state, kept as the full vector.  CASCI solves the electronic-structure problem of $M_j$ exactly within the active space, at exponential cost, and returns one real amplitude per electron configuration (with no magnetic field).  Dense state-vector simulation evaluates $\mathcal{O}_{\theta}$ exactly, but needs $O(2^{2N})$ memory, so this regime covers only small systems.

\section{Methods}

We introduce an architecture that produces circuits for state-vector and tensor-network supervision alike. For both cases, we present the Ansatz and the head that emits its parameters with permutation and size invariance.

\subsection{Ansatz}
\label{sec:brickwall_ansatz}
In the state-vector supervision regime, we use either a UCCSD or CEO circuit family \citep{romero2018ucc,ramoa2025ceo}.  UCCSD constructs a circuit from exponentiated single- and double-excitation generators, with one predicted angle assigned to every generator in a fixed order \citep{romero2018ucc}.  CEO instead combines qubit excitations acting on the same orbital support into shared generators, which reduces the entangling-gate cost and retains chemically structured excitation operators \citep{yordanov2021qeb,ramoa2025ceo}.

Because these circuit families contain nonlocal generators, their overlaps cannot be evaluated efficiently by tensor-network contraction, even when the target state is represented as an MPS.
To enable classically tractable training at the hundred-qubit scale, we introduce the brickwall Ansatz.

The brickwall Ansatz couples neighboring spatial orbitals, that is, adjacent sites in the one-dimensional MPS ordering.
Each active bond carries four angles per layer, so the parameter count grows linearly with the number of orbitals.  
Let $d$ denote the circuit depth, $\mathcal{B}_{\ell}(M)$ the set of disjoint neighboring-orbital pairs in layer $\ell$, and $R_g(\theta)$ the two-site rotation of type $g$.  The indices $g=1,\ldots,4$ refer, in order, to the spin-up Givens, spin-down Givens, pair-hopping, and spin-exchange rotations.  The parameter $\theta^{\mathrm{BW}}_{ij\ell g}(M)$ is the angle of rotation $g$ on bond $(i,j)$ in layer $\ell$, giving
\begin{equation}
U_{\mathrm{BW}}(M)=U_{d-1}(M)\cdots U_0(M),
\qquad
U_\ell(M)=\prod_{(i,j)\in\mathcal{B}_{\ell}(M)}
\left[
R_4\!\left(\theta^{\mathrm{BW}}_{ij\ell4}\right)
\cdots
R_1\!\left(\theta^{\mathrm{BW}}_{ij\ell1}\right)
\right]_{ij}.
\label{eq:brickwall_main}
\end{equation}

\subsection{Circuit prediction heads}
\label{sec:model}
\label{sec:heads}
For circuit family $a$, a head maps the inherited encoder output to the molecule-sized angles $\theta^{(a)}(M)$ that define the corresponding circuit. Three requirements fix the form of such a head: \emph{invariance} with respect to input permutations and rotations, compatibility with variable-size input and output, and output angles that are directly usable in the circuit, in the correct order.

\subsubsection{Brickwall head}
Brickwall angles are indexed by chain bonds instead of by excitations as in UCCSD and CEO, so this head reorders the orbital embeddings onto the chain of Sec.~\ref{sec:brickwall_ansatz} and propagates information along it. Fig.~\ref{fig:brickwall_head} in App.~\ref{app:model} shows the resulting data flow.  With $\mathbf{h}_i=\{\mathbf{h}_{iA}\}_A$ for the $i$-th chain site, layer $t$ of a residual chain graph network applies
\begin{equation}
\mathbf{h}^{(t+1)}_{iA}
=\mathbf{h}^{(t)}_{iA}
+W_{\mathrm{s}}\mathbf{h}^{(t)}_{iA}
+W_{\mathrm{L}}\mathbf{h}^{(t)}_{i-1,A}
+W_{\mathrm{R}}\mathbf{h}^{(t)}_{i+1,A},
\label{eq:chain_gnn}
\end{equation}
with equivariant maps $W$ shared by every site and every circuit layer.  Every angle is then read out from the two endpoints of its own bond.  Angles are periodic and network outputs are not, so the readout emits two real components and takes the angle as their direction in the plane:
\begin{align}
\left(r^{(1)},r^{(2)}\right)_{i,i+1,\ell,g}(M)
&=f_{g\ell}\!\left(\mathbf{h}_i,\mathbf{h}_{i+1},e_\ell\right),
\qquad g=1,\ldots,4,
\label{eq:bond_readout}\\
\theta^{\mathrm{BW}}_{i,i+1,\ell,g}(M)
&=\operatorname{atan2}\!\left(r^{(2)}_{i,i+1,\ell,g}(M),\,1+r^{(1)}_{i,i+1,\ell,g}(M)\right).
\label{eq:circular_main}
\end{align}
Here $f_{g\ell}$ builds an invariant bond feature by the inherited construction of Eq.~\eqref{eq:pair_feature}, concatenates the learned embedding $e_\ell$ of circuit layer $\ell$, and applies a residual multilayer perceptron whose two outputs are $r^{(1)}$ and $r^{(2)}$.  The offset of one places a zero-initialized readout at $(1,0)$, so every generated circuit starts at the identity and the loss at the Hartree--Fock overlap, as for the UCCSD and CEO heads (App.~\ref{app:model}).  One readout is kept per rotation type and circuit layer and shared by all bonds. The head emits every bond of every layer, and the parity mask $\mathcal B_\ell$ of Eq.~\eqref{eq:brickwall_main} selects those that act in layer $\ell$.

The new element is the chain propagation. The readout is the same inner product as in the UCCSD and CEO heads, described next, but it reads embeddings that Eq.~\eqref{eq:chain_gnn} has propagated along the chain.  Without Eq.~\eqref{eq:chain_gnn} and the orbital-interaction channels below, the head reduces to the M\=oLe readout on adjacent pairs, whose circuit barely leaves the Hartree--Fock state (App.~\ref{app:readout_ablation}).  The hydrogen-chain models use the head as written.  The molecular models add the orbital-interaction matrix (App.~\ref{app:heads}) that also fixes the Fiedler order of the chain (App.~\ref{app:data}), as a local bond weight in Eq.~\eqref{eq:bond_readout} and a nonlocal message in Eq.~\eqref{eq:chain_gnn}, so strongly coupled orbitals far apart inform each other's angles without extra Ansatz parameters (App.~\ref{app:model}).

\subsubsection{Fixed-order UCCSD and CEO heads}
These two heads, the dense heads, follow the amplitude readouts of M\=oLe~\citep{thiede2026mole}, which map the same embeddings to coupled-cluster amplitudes.  The scalar readout is unchanged, and the heads change only its target, a circuit angle, and the order of the output.  With $\mathbf{h}_{pA}$ the encoder embedding of orbital $p$ on atom $A$, a single-excitation angle is read from an occupied--virtual pair $(i,a)$ by an equivariant projection of $\mathbf{h}_{iA}$ and $\mathbf{h}_{aA}$, an inner product, and a sum over atoms, the pair feature of Eq.~\eqref{eq:pair_feature}. The sum over atoms makes the readout invariant to atom permutations and independent of the atom count.  Double excitations contract two such pair features, and the operator pools of both families resolve spin, so one orbital tuple carries several angles. Singles have $\alpha$ and $\beta$, and doubles have $\alpha\beta$, $\alpha\alpha$ and $\beta\beta$, which CEO subdivides further.  Each angle is one unconstrained scalar from a zero-initialized projection.  Appendix~\ref{app:model} gives the pair feature, the quadruple contraction, the spin sectors, and the pool order and block lengths of each head.

\section{Experiments}

\subsection{Datasets and benchmark}
\label{sec:datasets}

For transfer across molecules, we need training data that share atom types and orbital construction with the test molecules and that contain strong correlation.
We therefore build two datasets from QM7~\citep{blum2009gdb13, rupp2012qm7}, one with DMRG targets and one with exact state-vector targets.
Both stretch the molecular geometry to increase multireference character~\citep{karton_multiref}, and both use one active-space and orbital construction (App.~\ref{app:data}).

\dmrgdata sweeps the stretch factor and keeps one geometry per molecule, chosen so that the Hartree--Fock determinant no longer dominates the DMRG ground state (App.~\ref{app:data}).
It contains 7,165 active spaces of 16 to 88 qubits, with all STO-3G orbitals except frozen cores, split into 6,449 fitting and 716 checkpoint-selection molecules.
A larger training set keeps every swept geometry of the same fitting molecules with a Hartree--Fock overlap amplitude of at least $0.20$, a squared overlap of at least $0.04$. It holds 25,877 states over 6,447 molecules, about four per molecule.
Two fitting molecules have no geometry above that threshold and are left out of this set.
We evaluate the selected models without fine-tuning on \dmrgtest, 100 uniformly deformed QM9 molecules of 90 to 112 qubits, four to six isomers per molecular formula for twenty formulas.
Their targets enter neither optimization nor checkpoint selection.

On hydrogen chains, we fit on H$_6$, H$_{10}$, H$_{14}$, H$_{18}$, and H$_{22}$ (12--44 qubits), select checkpoints on H$_{26}$ and H$_{30}$, and hold out H$_{34}$--H$_{50}$ (68--100 qubits).
Appendix~\ref{app:data} gives the geometry, active space, orbital ordering, and DMRG bond dimension.

\svdata contains 30,000 records from 6,838 C/H/N/O parent molecules, each at up to five uniform bond-stretch factors from $1.2$ to $2.0$.
The active spaces have 16, 18, or 20 qubits, with 10,000, 10,000, and 9,999 records. One faulty record was removed.
The target is the lowest CASCI singlet state in the same localized-orbital basis as the Hartree--Fock input and the circuit operators.
We split by parent molecule, so every geometry of a held-out molecule stays outside training.

Two further sets probe strong correlation, N$_2$/def2-SVP and 25 low-Hartree--Fock QM9 molecules (App.~\ref{app:strong}).

Across all experiments, we use the iterative sequential matrix-product disentangler of \citet{ran2020mps} as a target-aware non-variational benchmark method for initial state preparation.
It compiles the complete target $\ket{\phi_{\mathrm{out}}(M_j)}$ of each test molecule directly, information that Overlapotron does not have at test time, and it does no learning across molecules.
We keep the benchmark non-variational, rather than refining its layers against the target \citep{rudolph2024decomposition}, because Overlapotron likewise emits its circuit in a single forward pass and spends no optimization on the test molecule. The two then differ in what they know about that molecule, not in how much they are optimized on it.

\subsection{Brickwall extrapolation on DMRG-MPS targets}
\label{sec:mps_results}

We study the brickwall in three settings: size extrapolation without molecular diversity, size extrapolation with molecular diversity, and scaling with circuit depth and training-set size.

\begin{figure*}[tb]
\centering
\includegraphics[width=\textwidth]{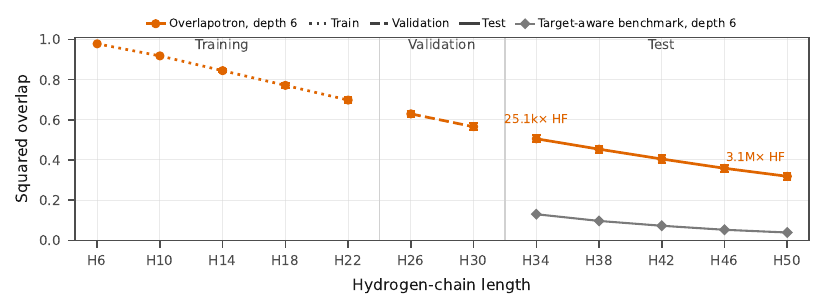}
\caption{Size extrapolation across the full hydrogen-chain sweep.  Overlapotron, the learned brickwall at depth six, is a mean over three training seeds with error bars of one standard error over them.  Line type marks the three spans: fitted on H$_6$--H$_{22}$ (dotted), checkpoint-selected on H$_{26}$ and H$_{30}$ (dashed), strictly held out on H$_{34}$--H$_{50}$ (solid).  The target-aware benchmark at depth six, compiled separately from each target MPS, is drawn on the held-out span.  Annotations at its two ends give the improvement factor of Overlapotron over Hartree--Fock (HF), which is too small to plot here.}
\label{fig:hchain_strict_test}
\end{figure*}

\paragraph{Brickwall extrapolates to longer chains.}
Hydrogen chains isolate size extrapolation from chemical diversity, because every length shares one composition and one orbital ordering rule.
The difficulty increases with chain length, as the Hartree--Fock overlap falls from $0.178$ on H$_6$ to $1.01\times10^{-7}$ on H$_{50}$ (Fig.~\ref{fig:hchain_strict_test}).
We train a depth-six brickwall on H$_6$--H$_{22}$ and use H$_{26}$ and H$_{30}$ as validation data to select a checkpoint.
The brickwall reaches a mean squared overlap of $0.4082\pm0.0179$ on the five strictly held-out chains H$_{34}$--H$_{50}$, a factor of $2.5\times10^{4}$ to $3.1\times10^{6}$ above the Hartree--Fock reference (Tab.~\ref{tab:hchain_strict_test}).
By comparison, the target-aware benchmark with six layers (the highest we compiled, App.~\ref{app:mps_loading}) reaches $0.0781$ on those chains. The brickwall is $5.2\times$ higher, and the margin grows with length, from $3.9\times$ on H$_{34}$ to $8.2\times$ on H$_{50}$.
Brickwall circuits also cost less, at $55\%$ of the benchmark's T count and $21\%$ of its T depth (Tab.~\ref{tab:ran_1q}). The T-depth ratio grows from $4.0\times$ on H$_{34}$ to $5.7\times$ on H$_{50}$.

\begin{table}[tb]
\centering
\small
\caption{
Squared overlap, gain over Hartree--Fock (HF), and T costs under one synthesis budget of $10^{-3}$ per circuit (App.~\ref{app:resources}). The target-aware benchmark is \citet{ran2020mps} at four layers (L4). On \svdata, learned entries are means over five training seeds $\pm$ the standard deviation of the seed means, on the 300 validation records. On \dmrgtest, entries are means over the 100 molecules $\pm$ one standard error, each learned model being three training seeds averaged molecule by molecule. The brickwall is the depth-six model trained on all 25,877 states, and Tab.~\ref{tab:qm9_arms} lists the other models. The benchmark costs synthesize each one-qubit unitary as one rotation (App.~\ref{app:resources}).
}
\label{tab:qm7_statevector_results}
\setlength{\tabcolsep}{4.5pt}
\begin{tabular}{lcrrrr}
\toprule
Method & Depth & Squared overlap & Gain over HF & T count & T depth \\
\midrule
\multicolumn{6}{l}{\svdata, state-vector targets} \\
Hartree--Fock & --- & $0.5986$ & $0$ & $0$ & $0$ \\
Target-aware benchmark & L4 & $0.8214$ & $+0.2228$ & $18{,}807$ & $3{,}880$ \\
brickwall & d4 & $0.7457\pm0.0006$ & $+0.1471$  & $10{,}442$ & $2{,}148$ \\
UCCSD & --- & $0.8195\pm0.0034$ & $+0.2208$  & $321{,}172$ & $318{,}997$ \\
CEO & --- & $0.8593\pm0.0022$ & $+0.2607$  & $321{,}172$ & $269{,}149$ \\
\midrule
\multicolumn{6}{l}{\dmrgtest, DMRG-MPS targets} \\
Hartree--Fock & --- & $0.3683\pm0.0101$ & $0$  & $0$ & $0$ \\
Target-aware benchmark & L4 & $0.6245\pm0.0119$ & $+0.2562$  & $129{,}420\pm916$ & $19{,}696\pm131$ \\
brickwall & d6 & $0.6419\pm0.0124$ & $+0.2736$  & $108{,}402\pm824$ & $3{,}796\pm3$ \\
\bottomrule
\end{tabular}
\end{table}

\paragraph{Brickwall exceeds the benchmark on larger molecules.}
For chemically diverse extrapolation, we train a depth-six brickwall on all 25,877 QM7 training states and test on \dmrgtest (Fig.~\ref{fig:overview}b).
On paired molecules, the brickwall surpasses the four-layer target-aware benchmark by $+0.017$ ($95\%$ CI $[0.012, 0.023]$; $[0.011, 0.024]$ with molecules clustered by formula) and an eight-layer version by $+0.012$ ($[0.007, 0.017]$; $[0.005, 0.019]$ clustered; Tab.~\ref{tab:per_molecule_qm9}).
The brickwall uses $84\%$ of the four-layer benchmark's T count and $19\%$ of its T depth (Tab.~\ref{tab:qm7_statevector_results}).
With targets regenerated at $\chi=500$ and $1000$, the gain is $0.271$ and $0.269$, with the ranking unchanged (App.~\ref{app:chi}).
The prediction reaches $90\%$ of the per-molecule optimum of the brickwall angles, and at a matched T count it leads the benchmark before and after refining both against the target (App.~\ref{app:ceiling}).

\paragraph{Strong correlation needs new training data.}
On N$_2$/def2-SVP at unseen active spaces (20, 26 orbitals) and unseen bond lengths ($2.1$--$2.6$~\AA), a depth-six brickwall trained on smaller N$_2$ active spaces reaches $0.487$ and $0.460$ from Hartree--Fock $0.166$ and $0.156$, matching the eight-layer benchmark ($0.475$, $0.460$).
On 25 QM9 molecules with squared Hartree--Fock overlap $0.01$--$0.2$, the brickwall trained on the 25,877 QM7 states reaches $0.205$ from $0.089$, on par with the two-layer benchmark ($0.202$) but below the eight-layer one ($0.238$; App.~\ref{app:strong}).
Closing this gap needs training data in the low-overlap regime, many chemically diverse molecules whose Hartree--Fock overlap is small, which do not yet exist at these sizes. We leave building them to future work.

\paragraph{The gain grows with depth and training-set size.}
The gain of the brickwall grows with both circuit depth and training-set size (Fig.~\ref{fig:overview}b and c).
For models trained on \dmrgdata and evaluated on \dmrgtest, the gain over Hartree--Fock rises from $0.222\pm0.006$ at depth three through $0.245\pm0.006$ at four and $0.254\pm0.006$ at five to $0.261\pm0.006$ at depth six (Tab.~\ref{tab:qm9_arms}).
The depth-six gain matches the four-layer target-aware benchmark, with a molecule-paired difference of $0.005$ and a $95\%$ confidence interval of $[-0.001,0.011]$ over the 100 test molecules.
Every depth is an average over three training runs that differ only in their seed, taken molecule by molecule.
Appendix~\ref{app:per_molecule_qm9} provides results by molecule, formula, and qubit count.

The gain also grows with more molecules and with more geometries for those molecules (Fig.~\ref{fig:overview}c).
We trained a depth-six brickwall on nested subsets of \dmrgdata of increasing size, which differ in the number of molecules and hold one geometry per molecule.
The models were selected using the same 716 validation molecules and evaluated on \dmrgtest.
The mean gain over Hartree--Fock rises monotonically from $0.182$ at 100 molecules to $0.261$ at 6,449 molecules, within $0.001$ of the eight-layer target-aware benchmark.
The improvement is logarithmic, at $0.043$ of overlap per factor of 10 ($R^2=0.98$).
The brickwall trained on all 25,877 states, the same molecules with about four geometries each, improves from $0.261$ to $0.274\pm0.006$.
Gains from more geometries per molecule are smaller than gains from more molecules.

\paragraph{Both the encoder and the new head carry the gain.}
Depth-six models trained on 500 QM7 molecules separate the encoder from the new head (App.~\ref{app:readout_ablation}).
Removing the chain propagation from the brickwall head loses about $90\%$ of the gain over Hartree--Fock, and replacing the M\=oLe embeddings by the Hartree--Fock MO coefficient matrix halves it.

\subsection{Ansatz dependency on the state-vector targets}
\label{sec:uccsd_results}

In the CASCI state-vector regime of Sec.~\ref{sec:supervision}, all three heads gain substantially over the Hartree--Fock reference (Tab.~\ref{tab:qm7_statevector_results}).
We trained Overlapotron on \svdata to produce UCCSD, CEO, and depth-four brickwall Ansatz families.
Scoring uses 300 validation records of the 30,000-record dataset and reports the sample standard deviation across five training seed means.
These molecules exclude every training parent molecule but were used to select the checkpoints.
CEO reaches the highest overlap of the four methods, with UCCSD and the benchmark following within $0.04$ of it.
The brickwall loses $0.11$ of overlap but costs only $3\%$ of the T count of the dense families and $55\%$ of the benchmark's T depth.

\section{Discussion}

Overlapotron predicts state-preparation circuit parameters from the molecule alone, for molecules it has not seen and at active-space sizes beyond its training data.
On exact state-vector targets, the CEO head reaches the highest overlap, and the depth-four brickwall trails it by $0.11$ at $3\%$ of the T count of the dense families (Sec.~\ref{sec:uccsd_results}).
On DMRG targets, one brickwall model trained on QM7 molecules of at most 88 qubits transfers to QM9 molecules of 90 to 112 qubits, and a second model trained on H$_6$--H$_{22}$ extrapolates to chains up to more than twice the longest training length (Sec.~\ref{sec:mps_results}).
In both DMRG settings, the predicted circuits exceed the target-aware benchmark at $55\%$ to $84\%$ of its T count and about a fifth of its T depth.
Two design choices support this transfer.
The equivariant encoder and the invariant heads keep the parameter count fixed while the output size follows the molecule. The brickwall head predicts its angles along the chain of the target MPS, so the loss contracts as a tensor network at any size.
The zero-shot overlap grows with the logarithm of the number of training molecules and has not saturated at the size of QM7 (Fig.~\ref{fig:overview}c), so larger training sets are the most direct route to higher overlap.
These results support a workflow in which target states are computed classically for tractable molecules and Overlapotron is applied beyond that range.

\subsection{Limitations}
\label{sec:limitations}
\textbf{Targets.}
The DMRG targets have a fixed bond dimension, 250 for the molecules and 500 for the hydrogen chains.
On \dmrgtest, the overlaps converge with $\chi$ (App.~\ref{app:chi}), which does not establish convergence to the exact ground state. 
The state-vector targets are exact within their active space.

\textbf{Benchmark.}
The benchmark of \citet{ran2020mps} runs at a fixed layer count with no per-target optimization.
\citet{rudolph2024decomposition} reach higher fidelity at the same depth by variationally refining its layers. That refinement needs the target state and could equally start from our predicted circuit.
Loaders with depth logarithmic in the register~\citep{malz2024logdepth} need measurement and feedforward and fall outside our cost model.
Our margin over the benchmark also depends on training data. The brickwall matches the four-layer benchmark with 6,449 training molecules and exceeds it only with all 25,877 training states.

\textbf{Cost model.}
The T-cost estimates assume all-to-all connectivity and one synthesis budget per circuit, and they exclude routing, error correction, and magic-state distillation.

\textbf{Failures and scope.}
On the state-vector set, a few geometries receive a circuit whose overlap is below that of Hartree--Fock, and one C$_5$H$_8$O$_2$ geometry reaches an overlap near $10^{-7}$ under UCCSD and CEO. A prepared state therefore needs a check, such as its energy, before use.
The brickwall gains least where the Hartree--Fock overlap is below $0.20$. On the 59 such \svdata records, it gains $0.014$ where CEO gains $0.512$, and the one such \dmrgtest molecule is the weakest record for every method (App.~\ref{app:per_molecule}).
Both DMRG training sets contain such geometries, but only one \dmrgtest molecule probes this regime.
Except for the N$_2$ study in def2-SVP, all experiments use STO-3G active spaces of C/H/N/O molecules from one automated procedure, and the brickwall head uses a supplied orbital ordering that we do not ablate.

\subsection*{AI use statement}
In this work, we used generative AI tools to implement methods.
This use includes the model, training, and evaluation code, the target-aware benchmark, and the T-count and T-depth estimates.
We also used these tools to write the code that generates, converts, and reformats our datasets.
The dataset targets come from classical CASCI and DMRG calculations, not from generative AI.
We also used these tools for feedback on our research methodology and experiments, and to help interpret results.
We have not used generative AI tools to develop theoretical models or conceptual frameworks, or to formulate mathematical claims.
We have not used them to provide critical ingredients for proofs, to propose or refine hypotheses, or for translation.
The writing of proofs and qualitative or thematic data analysis are not applicable to this work.
Additionally, we used generative AI tools to suggest experimental parameters and to create and edit analysis code and figures.
We also used them to draft parts of the paper, to edit the text for readability, and to identify relevant literature.
We have reviewed all AI-assisted work.
The authors reviewed and tested all AI-written code.
We checked each reported number against the result files and logs.
We checked the circuit definitions and derivations by hand and against the implementation.
The authors decided which AI feedback on methodology to act on, and we checked each AI-assisted interpretation against the results.
Before submission, we checked every citation by hand against its source.
We take responsibility for the final content of this work, including text, claims or artifacts produced with the aid of generative AI.

\subsection*{Ethics statement}
This work uses no human subjects and no personal data.
The molecular geometries come from the public QM7~\citep{blum2009gdb13,rupp2012qm7} and QM9~\citep{ruddigkeit2012gdb17,ramakrishnan2014qm9} datasets.
The hydrogen chains are model systems that we construct.
The intended use is the preparation of initial states for the quantum simulation of molecules, with possible benefits for chemistry, drug discovery, and materials science.
The method predicts the parameters of circuits that prepare approximate ground states.
It does not design molecules, and it does not predict toxicity or synthesis routes.
Thus, we see no misuse risk beyond that of standard quantum-chemistry software.

\subsection*{Reproducibility statement}
Section~\ref{sec:problem} defines the learning problem and the overlap loss.
Section~\ref{sec:input} and App.~\ref{app:model} give the model input and the encoder.
Section~\ref{sec:heads} and App.~\ref{app:model} specify the three circuit-prediction heads.
Appendix~\ref{app:circuit_families} defines the brickwall Ansatz completely, with its gate order and the sign convention of every angle.
Appendix~\ref{app:mps_loading} gives the settings of the target-aware benchmark.
Appendix~\ref{app:data} describes how we build the active spaces, the deformed geometries, and the CASCI and DMRG targets.
Appendix~\ref{app:training} and Tab.~\ref{tab:training_hyperparameters} list the model sizes, optimizer settings, schedules, and seeds.
Tables~\ref{tab:qm7_statevector_results}, \ref{tab:qm9_arms}, and~\ref{tab:hchain_strict_test} give the numbers behind the result figures.
We will release the code for the model, training, evaluation, benchmark, and T-cost estimates in a public repository.
We will also release the three molecular datasets and the hydrogen-chain targets from the public QM7 and QM9 sets.

\bibliographystyle{plainnat}
\bibliography{references}

\clearpage
\appendix

\section{Brickwall Ansatz}
\label{app:circuit_families}

This appendix gives the complete mathematical definition of the brickwall family summarized in Sec.~\ref{sec:brickwall_ansatz}, including its generator ordering, locality, and conserved quantities.

\begin{figure}[t!]
\centering
\includegraphics[width=\textwidth]{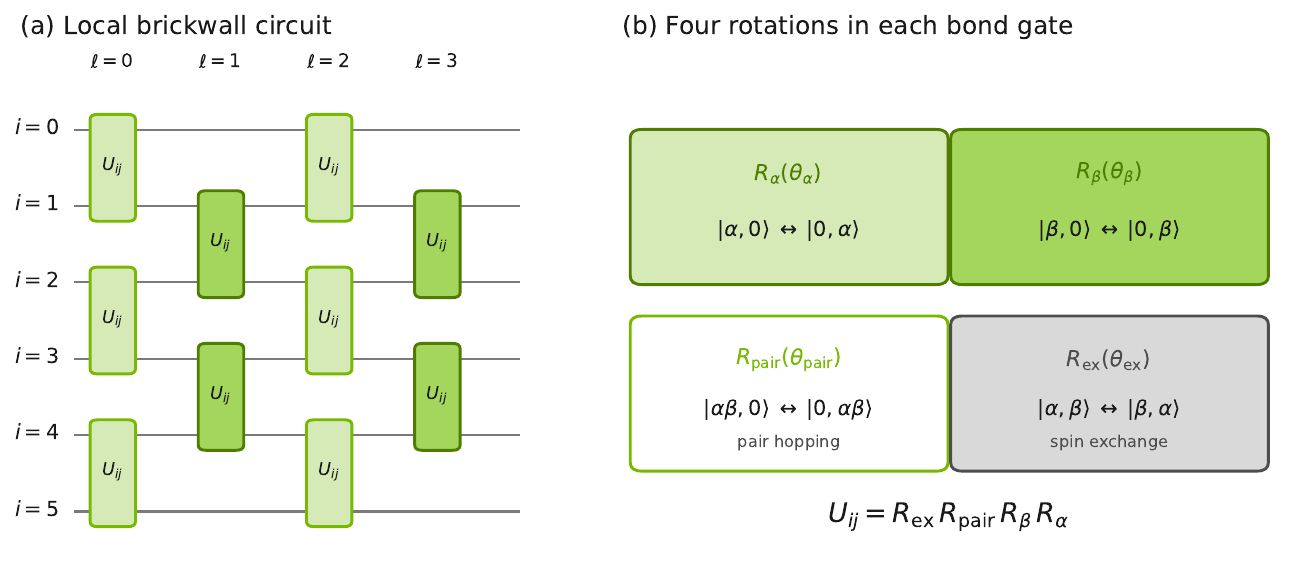}
\caption{Brickwall Ansatz applied to the Hartree--Fock product state.  (a) Neighboring spatial-orbital sites are coupled in alternating even (pale) and odd (dark) layers. All bond gates within one layer act on disjoint sites and can be executed in parallel.  (b) Each bond gate $U_{ij}$ is the ordered product of spin-up and spin-down Givens rotations, pair hopping, and spin exchange, drawn as $R_\alpha$, $R_\beta$, $R_{\mathrm{pair}}$, and $R_{\mathrm{ex}}$ for $R_1$ to $R_4$ of Eq.~\eqref{eq:brickwall}.  The arrows show the coupled local occupation sectors. For a Givens rotation, the unshown opposite-spin occupations are unchanged spectators.}
\label{fig:brickwall_ansatz}
\end{figure}

We apply the circuit illustrated in Fig.~\ref{fig:brickwall_ansatz} to the Hartree--Fock product state and arrange the localized spatial orbitals in the same one-dimensional order as the MPS. Each spatial orbital is one site carrying the four-valued occupation index of Sec.~\ref{sec:supervision}, written $\ket{0}$, $\ket{\alpha}$, $\ket{\beta}$ and $\ket{\alpha\beta}$ for empty, one spin-up electron, one spin-down electron, and double occupation, and indexed in that order. The symbol $\ket{0}$ therefore denotes an empty spatial orbital, not the initial state of every site. A two-site label $\ket{a,b}$ puts site $i$ first. The circuit consists only of two-site gates between neighboring spatial orbitals. This matching between the circuit geometry and the MPS ordering allows the circuit and target state to be contracted as a one-dimensional tensor-network strip at fixed circuit depth \citep{haghshenas2022mps}.

On each neighboring pair $(i,j)$, we use four real rotations, indexed $g=1,\dots,4$: the $\alpha$- and $\beta$-spin Givens rotations, pair hopping, and spin exchange (Fig.~\ref{fig:brickwall_ansatz}b).  We number the spin orbitals with the $\alpha$ mode of a site before its $\beta$ mode, so site $i$ occupies modes $2i$ and $2i+1$ and two adjacent spatial orbitals occupy four contiguous modes.  With $a^{\dagger}_{i\sigma}$ for creation in the spin orbital $(i,\sigma)$ and $n_{i\sigma}$ for its occupation, the bare excitations behind them are
\begin{align}
E_1&=a^{\dagger}_{j\alpha}a_{i\alpha}, &
E_2&=a^{\dagger}_{j\beta}a_{i\beta}, \nonumber\\
E_3&=a^{\dagger}_{j\alpha}a^{\dagger}_{j\beta}a_{i\beta}a_{i\alpha}, &
E_4&=a^{\dagger}_{i\beta}a^{\dagger}_{j\alpha}a_{j\beta}a_{i\alpha},
\label{eq:zfree_excitations}
\end{align}
and the generators the implementation rotates with are
\begin{equation}
A_1=(-1)^{n_{i\beta}}\!\left(E_1-E_1^{\dagger}\right),
\quad
A_2=(-1)^{n_{j\alpha}}\!\left(E_2-E_2^{\dagger}\right),
\quad
A_g=E_g-E_g^{\dagger}\ \ (g=3,4).
\label{eq:zfree_generators}
\end{equation}
Each rotation is then
\begin{equation}
R_g(\theta_g)
=
I+(\cos\theta_g-1)P_g+\sin\theta_g A_g
=
\exp\!\left(\theta_gA_g\right),
\qquad
P_g=-A_g^2 .
\end{equation}
Each $A_g$ is real and skew-symmetric, so $R_g$ is a real orthogonal matrix and is the identity at $\theta_g=0$, and $P_g$ projects onto its support, which is what the closed form requires.  The implementation applies generators $g=1,2,3,4$ in that order, so the bond-gate matrix is $R_4R_3R_2R_1$.  Since no $A_g$ connects local basis states of different electron number and spin projection $(N_{\mathrm{e}},2S_z)$, the full circuit conserves particle number and spin-$z$ projection, but it does \emph{not} in general conserve $S^2$.

A fermionic excitation between two sites is in general nonlocal, its Jordan--Wigner string covering every mode in between \citep{jordan1928wigner}.  Here, the two sites are adjacent, so their four modes are contiguous and every string stays inside them. Each bond gate is therefore exactly a two-site operator, as the strip contraction needs.

The gates are arranged in a brickwall pattern. Even layers act on
$(0,1),(2,3),\ldots$, and odd layers act on $(1,2),(3,4),\ldots$.  The bonds within one layer are disjoint and can be applied in parallel.  Defining
\begin{equation}
U_{\ell}
=
\prod_{(i,j)\in\mathcal{B}_{\ell}}
\left[R_4R_3R_2R_1\right]_{ij,\ell},
\qquad
U_{\mathrm{BW}}=U_{d-1}\cdots U_1U_0,
\label{eq:brickwall}
\end{equation}
where $\mathcal{B}_{\ell}$ denotes the set of bonds that have the parity of layer $\ell$, gives the depth-$d$ circuit, applied in increasing layer order.

\section{Dataset generation}
\label{app:data}

\subsection{State vector target states}

We limit the target active spaces of \svdata to 20 qubits, since state-vector simulations are expensive and training requires the overlap evaluation to be fast enough. The dataset should contain a large number of molecules of the same family, and the systems should be strongly correlated, because strongly correlated systems would be the primary targets for quantum computing applications.

We therefore start from the QM7 dataset of organic molecules~\citep{blum2009gdb13, rupp2012qm7}. We stretch all the bonds of a molecule by factors of $1.2$, $1.4$, $1.6$, $1.8$ and $2.0$ to introduce strong correlation. Given the size of these molecules, the 20-qubit limit means that we have to define an \emph{active space}, a subset of orbitals to treat on the quantum computer. This choice should be consistent across molecules, automated so that it can scale, and lead to a set of localized orbitals that facilitate transferability.

Although the atomic valence active space (AVAS) method~\citep{sayfutyarova2017automated} is automated, in our tests it did not result in well-localized orbitals, especially in the small active space sizes chosen. We therefore use our own procedure for active-space selection and construction.

First, we identify an arbitrary bond near the center of the molecule, which is the focus of the active space. We also define a target active-space size $N_{act}$ of either 16, 18 or 20 qubits. Then, we select atoms starting from the stretched bond and extending outwards until the number of electrons and expected valence virtual orbitals is high enough. Once these atoms are selected, active-space construction proceeds as follows:
\begin{itemize}
    \item Run a closed-shell restricted Hartree--Fock calculation in STO-3G. Perform stability analysis and follow any imaginary modes until the calculation converges to a local minimum, as verified by second derivatives.
    \item Localize the orbitals using the intrinsic bond orbital (IBO) method~\citep{knizia2013intrinsic}, separately for occupied and virtual orbitals.
    \item Compute the intrinsic-atomic-orbital population of the occupied orbitals on the selected atoms.
    \item Select the $N_{act} / 2$ spin-orbitals with the highest populations. If there is a tie ($10^{-3}$ threshold), also include the tied spin-orbitals.
    \item Rank the occupied orbitals by increasing pseudo-energy (expectation value of the Fock operator).
    \item Assign each virtual orbital to the occupied orbital with which it has the highest exchange integral.
    \item For each occupied orbital in the active space, starting with the highest energy and going down:
    \begin{enumerate}
        \item Include the virtual orbital assigned to it with the largest exchange integral.
        \item If the exchange integrals of the next virtual orbitals are within $10^{-3}$ Ha, also include them,
    \end{enumerate}
    until at least $N_{act} / 2$ virtual spin-orbitals have been included. 
\end{itemize}
The virtual orbitals are then stored in that order. Two properties of this procedure matter for the dataset:
\begin{enumerate}
    \item Since we include orbitals when ties happen, the final active space may be larger than the target. We generate active spaces for slightly more data points than we need and post-select. Active spaces are then chosen more consistently, and degenerate orbitals are not arbitrarily split between the active and the inactive space.
    \item We specify a fixed ordering for the occupied and virtual active orbitals. This order does not matter for the M\=oLe encoder, since the encoder is equivariant under orbital permutation.
\end{enumerate}

Once the active space is selected, we compute the corresponding target state vector. In these highly stretched molecules, the true ground state is not always a singlet, but we target the lowest singlet state, which keeps the model and the dataset simpler. In PySCF, CASCI calculations are performed in the determinant basis and enforce $S_{z}$ but not $S^2$, so states of higher spin than singlets can be obtained. To ensure that the calculation converged on the intended state, we added a penalty term (as implemented in PySCF) to enforce $S^2 = 0$. We also requested convergence of 3 roots, because the Davidson procedure can sometimes select the wrong eigenstate.

After generating the dataset, we discovered that, for highly symmetric molecules, an excited singlet state could still be obtained if the initial guess was in the wrong irreducible representation. Adding a small amount of noise to the initial guess can alleviate this problem. We removed the affected data point and verified that the remaining points in \svdata were unaffected.

\subsection{DMRG target states}
Three datasets carry DMRG targets, and every DMRG optimization below uses an
energy convergence tolerance of $10^{-4}$.  Two of them place the orbitals
along the MPS chain in Fiedler order, the ordering obtained from the
orbital-interaction matrix $\widetilde K$ of Eq.~\eqref{eq:orbital_interaction} by forming
the graph Laplacian $L=D-\widetilde K$ with $D_{ii}=\sum_j\widetilde K_{ij}$
and sorting the entries of its second-lowest eigenvector, the Fiedler
vector~\citep{barcza2011fiedler,olivaresamaya2015dmrg}.

\paragraph{Hydrogen chains.}
The geometries are equally spaced linear STO-3G chains at a nearest-neighbor separation of $2.5$~\AA, with every
MO kept in the active space and no deformation applied, because the separation alone
makes them strongly correlated.  Their targets are optimized at bond dimension
500 in a fixed chain ordering, each localized bonding orbital followed by its
antibonding partner.  Fiedler ordering is not used here because it is
degenerate on a chain. The two orbitals of one bond couple to the rest almost
identically, so their Fiedler components fall within $10^{-5}$ of each other.
Their relative order is then decided by the last bits of the self-consistent-field solution, which
is not reproducible past about thirty sites. Since an MPS is stored in site
order, the stored states of a dataset cannot be read back if its ordering is not reproducible.

\paragraph{QM7 molecules, one geometry each.}
At its equilibrium geometry, a molecule is usually dominated by its Hartree--Fock determinant and is therefore trivial
for any Ansatz. We therefore deform the geometries of \dmrgdata. Each is uniformly stretched and
swept until the Hartree--Fock determinant stops dominating the DMRG ground
state.  The sweep targeted a Hartree--Fock overlap amplitude between $0.20$ and
$0.50$, a squared overlap of $0.04$ to $0.25$, which 5,173 of the 7,165
molecules reached. For each remaining molecule, we retain the closest
successfully swept geometry rather than dropping it, so the dataset is not
filtered by how easy its Hartree--Fock reference happens to be.  The targets are optimized at bond
dimension 250 in Fiedler orbital ordering.

\paragraph{QM7 molecules, all swept geometries.}
The 25,877-state QM7 training set uses the same sweep and keeps more of it.  \dmrgdata retains one geometry per
molecule and discards the other points the sweep had already computed, whereas
this set keeps every swept point of the same fitting molecules with a Hartree--Fock overlap amplitude of at least $0.20$, a squared overlap of at least $0.04$.  This selection gives 25,877 states in the same active spaces of 16 to 88 qubits and at the same bond
dimension 250 in Fiedler ordering.  The retained uniform stretch runs from
$1.00$ to $2.24$ with a median of $1.20$.

\paragraph{QM9 test molecules.}
For \dmrgtest, the same procedure is applied to QM9,
with only the selection changed so that every test active space exceeds every
training one.  Molecules are restricted to C, H, N and O and to at least 90
qubits under the same frozen-core STO-3G counting, which admits only the QM9 molecules of eight and nine heavy atoms.  Twenty formulas pass that filter, and the
hundred test molecules are four to six isomers of each, so that no single
composition dominates the sample. They span 90 to 112 qubits, and \dmrgdata ends at 88.  Their geometries
are swept the same way and their targets optimized at the same bond dimension
250 in Fiedler ordering, and the retained uniform stretch runs from $1.09$ to
$1.40$ with a median of $1.28$.  Three of the hundred lie inside the target
window of the QM7 sweep, and the remaining ninety-seven are the nearest swept points outside it,
all on the high side, so the realized squared overlap spans $0.102$ to $0.641$
with a median of $0.354$.

\subsection{Orbital localization and ordering}
\label{app:orbital_ordering}
In the molecular DMRG experiments, the orbitals are localized with the IBO method~\citep{knizia2013intrinsic} and placed on the MPS chain in Fiedler order.  The Fiedler order puts strongly coupled orbitals close on the chain, which keeps the MPS compact and lets the nearest-neighbor brickwall be contracted with it efficiently.  The state-vector experiments order the orbitals differently, but the M\=oLe encoder is equivariant to a permutation of the orbitals by construction (App.~\ref{app:mole}), and the UCCSD and CEO heads index their angles by orbital tuples, so these models do not depend on the order in which the orbitals are listed.  By contrast, the brickwall head reads the chain order and therefore needs the supplied ordering.

Within the active space, the orbitals can be localized by any method without changing the active-space Hamiltonian or its eigenvalues.  The inactive occupied and virtual spaces can also be localized freely, as long as the localization does not mix different orbital spaces.  The main transferability question therefore lies in the construction of the active space.  A rigorous study would consider diverse molecular systems together with diverse methods of active-space selection, which is outside the scope of this work.

\section{Model architecture details}
\label{app:model}
\subsection{Input representation}
\label{app:input}
Each molecular orbital of Sec.~\ref{sec:input} is expanded in the atom-centered atomic-orbital basis as
\begin{equation}
\psi_p(\mathbf{r})
= \sum_A
  \sum_{k \in \mathcal{K}_A}
  \sum_{\ell \in \mathcal{L}_{A,k}}
  \sum_{m=-\ell}^{\ell}
  C_{pA,k\ell m}
  \phi_{k\ell}^{m}(\mathbf{r}-\mathbf{R}_A),
\end{equation}
where $p$ indexes the MO, $A$ indexes atoms, and $k,\ell,m$ label the radial shell and the angular-momentum channel.  The coefficients $C_{pA,k\ell m}$ are entries of the Hartree--Fock coefficient matrix in this basis, so they specify how much the basis function $\phi_{k\ell}^m$ on atom $A$ contributes to the orbital $\psi_p$.

Different atom types carry different numbers of basis functions, so the raw coefficient blocks do not have the same number of radial channels for every atom.  Following M\=oLe, we zero-pad them to a common set of irreducible-representation channels for each $\ell$, which gives the standardized input tensor $C^{\mathrm{padded}}_{pA,k\ell m}$.  After padding, the index range of $(k,\ell,m)$ is the same for every atom $A$, and entries corresponding to basis functions absent on a particular atom are zero.

\subsection{Shared encoder and invariances}
\label{app:mole}
The encoder is inherited from M\=oLe \citep{thiede2026mole}.  Its input is the padded coefficient tensor of App.~\ref{app:input}, one equivariant feature vector $C^{\mathrm{padded}}_{pA}$ per orbital $p$ and atom $A$, with the atom types and positions. Its output is one equivariant embedding $\mathbf h_{pA}$ per (orbital, atom) pair.  No learned weight is indexed by an orbital or an atom, so the same weights apply to any number of either.  An equivariant linear layer maps every $C^{\mathrm{padded}}_{pA}$ to the hidden representation \citep{geiger2022e3nn}, and each of the four encoder layers then applies two residual blocks, each followed by an equivariant layer normalization.

\emph{Orbital-wise attention} mixes orbitals at fixed atom.  Equivariant linear maps give a query, key, and value for each attention head $\eta$. The queries and keys of orbital $p$ are concatenated over atoms into $\mathbf q^{(\eta)}_p$ and $\mathbf k^{(\eta)}_p$, and
\begin{equation}
a^{(\eta)}_{pq}=\frac{\langle\mathbf q^{(\eta)}_p,\mathbf k^{(\eta)}_q\rangle}{\|\mathbf q^{(\eta)}_p\|\,\|\mathbf k^{(\eta)}_q\|},
\qquad
\mathbf u_{pA}=\sum_\eta w_\eta\sum_q a^{(\eta)}_{pq}\,\widehat{\mathbf v}^{(\eta)}_{qA},
\label{eq:mole_attention}
\end{equation}
with normalized values $\widehat{\mathbf v}$, learned head weights $w_\eta$, and no softmax.  The update is equivariant and a sum over orbitals, so the block accepts any number of them.

\emph{Geometric message passing} mixes atoms at fixed orbital. A MACE interaction and equivariant product basis \citep{batatia2022mace} update $\mathbf h_{pA}$ from the atoms within the radial cutoff of $A$ in the same orbital graph, with the same weights for every orbital.

The model output is not a geometric object but a collection of scalar angles indexed by molecular orbitals.  It must therefore be invariant, rather than equivariant, to a change of molecular frame or atom ordering.  Translation invariance follows from using only relative atomic positions. Equivariant message passing, permutation-symmetric aggregation, and scalar head outputs give the corresponding rotation, reflection, and atom-permutation invariances.

A separate input ambiguity is the sign of the molecular orbitals, which are defined only up to sign. The encoder reads the coefficient matrix directly, so the architecture does not enforce invariance to this sign.  Every record therefore carries its coefficients, its integrals, and its target in the same orbital basis, the one its source produced, and no rephasing is applied on import.

\subsection{Head details}
\label{app:heads}
All three heads end in a zero-initialized projection, so every generated circuit starts at the identity and the loss at the Hartree--Fock overlap.

\begin{figure*}[!t]
\centering
\includegraphics[width=\textwidth]{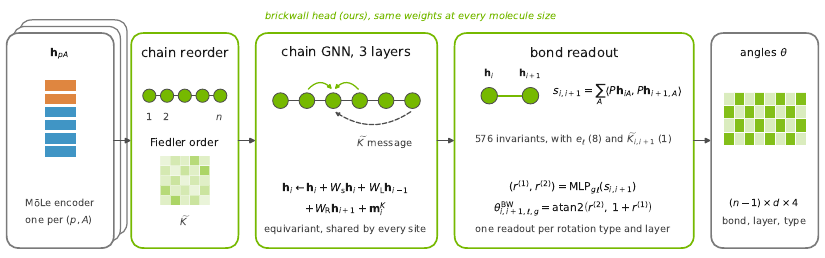}
\caption{The brickwall head of Sec.~\ref{sec:heads}, which turns the inherited encoder output into the angles of Eq.~\eqref{eq:brickwall_main}. One equivariant embedding per orbital and atom is reordered onto the Fiedler chain, propagated along it by Eq.~\eqref{eq:chain_gnn}, and read out per bond by Eq.~\eqref{eq:bond_readout} and the circular map of Eq.~\eqref{eq:circular_main}.  The dashed arrow is the orbital-interaction message $\mathbf m^{K}$ of the molecular models.  Channel counts are those of the depth-six molecular models.  No learned weight depends on molecule size, and only the emitted tensor, of shape $(N-1)\times d\times4$ for $N$ orbitals ($n$ in the drawing) and $d$ layers, grows with it.}
\label{fig:brickwall_head}
\end{figure*}

\paragraph{Fixed-order UCCSD and CEO heads.}
The single-excitation readout of Sec.~\ref{sec:heads} reads an occupied--virtual pair $(i,a)$ with an equivariant projection $P$ followed by a contraction over atoms,
\begin{equation}
s_{ia}=\sum_A\left\langle P\mathbf{h}_{iA},\,P\mathbf{h}_{aA}\right\rangle,
\label{eq:pair_feature}
\end{equation}
and a residual multilayer perceptron maps the invariant pair feature to the output channels.  Before the projection, each orbital embedding is normalized by its own norm over the joint atom and feature axes, so that the feature measures the alignment of two orbital embeddings rather than their magnitudes.

Double excitations use two independent equivariant occupied--virtual products, whose pair features are normalized the same way over the joint atom and feature axes, contracted into a quadruple feature $s_{iajb}$, and symmetrized under $(i,a)\leftrightarrow(j,b)$. The symmetrization matches the exchange symmetry of the double-excitation generator itself.  For $n_o$ occupied and $n_v$ virtual orbitals, the UCCSD head emits
\begin{equation}
\theta^{\mathrm{UCCSD}}\in
\mathbb R^{2n_on_v}\oplus
\mathbb R^{(n_on_v)^2}\oplus
\mathbb R^{\binom{n_o}{2}\binom{n_v}{2}}\oplus
\mathbb R^{\binom{n_o}{2}\binom{n_v}{2}},
\end{equation}
the singles first, with the $\alpha$ and $\beta$ sectors of one pair $(i,a)$ adjacent rather than in separate blocks, then $T_2^{\alpha\beta}$, $T_2^{\alpha\alpha}$ and $T_2^{\beta\beta}$, the same-spin blocks running over $i<j$ and $a<b$.  The CEO head reads the same orbital keys and widens the readout to the channels the CEO pool requires, one per single, two $A/B$ channels per mixed-spin double, and six per same-spin quadruple, which are three pairings times the $A/B$ variants. We gather the channels into the canonical CEO angle vector.

Both contractions are indexed by spatial orbitals while the pools are indexed by spin orbitals, and the gap is closed by a bias learned per spin sector and shared by every orbital tuple.  The UCCSD head uses two for the singles and three for the doubles, reading $s_{iajb}$ at the quadruples with $i<j$ and $a<b$ for the same-spin blocks.  The CEO head uses two for the singles and two for the same-spin doubles. Its mixed block needs none, because it carries a single spin type and the per-channel bias of its own readout already covers it.  Two sectors of one orbital tuple therefore differ by a single learned number, and since the biases are zero-initialized along with the output projections, the head starts spin symmetric as well as at the identity.

\paragraph{Brickwall head.}
In the circular parameterization of Eq.~\eqref{eq:circular_main}, the offset $1$ in the cosine channel keeps the zero-initialized readout away from the branch cut of $\operatorname{atan2}$, while gradients still reach $\theta$ through the sine channel.

The molecular models also take the exchange between orbitals as an input, through the orbital-interaction matrix of the Fiedler ordering,
\begin{equation}
K_{ij}=\left|(ij|ji)\right|+10^{-7}\left|h^{(1)}_{ij}\right|,
\qquad
\widetilde K_{ij}=\frac{K_{ij}}{\max_{p\ne q}K_{pq}},
\quad \widetilde K_{ii}=0,
\label{eq:orbital_interaction}
\end{equation}
built from the exchange integrals with a small one-electron tie breaker, and normalized so that its entries are comparable across molecules of different size.  The molecular brickwall head uses it on two channels.  The bond readout of Eq.~\eqref{eq:bond_readout} takes the adjacent weight as a further argument, $f_{g\ell}(\mathbf{h}_i,\mathbf{h}_{i+1},e_\ell,\widetilde K_{i,i+1})$, and the chain network of Eq.~\eqref{eq:chain_gnn} gains the nonlocal message
\begin{equation}
\mathbf{m}^{K}_{iA}=\sum_j
\frac{\widetilde K_{ij}}{\sum_r\widetilde K_{ir}}\,
W_K\mathbf{h}^{(t)}_{jA},
\label{eq:exchange_message}
\end{equation}
added on the right-hand side, which reaches strongly coupled orbitals that the two chain neighbors miss.  Neither channel adds a parameter to the Ansatz.  The hydrogen-chain models switch both off and so use Eqs.~\eqref{eq:chain_gnn} and~\eqref{eq:bond_readout} as written in the main text.

\section{The target-aware non-variational benchmark}
\label{app:mps_loading}
\paragraph{Settings.}
The sequential matrix-product disentangler of Sec.~\ref{sec:datasets} splits each four-state spatial-orbital site exactly into interleaved $\alpha/\beta$ qubit sites. It then extracts successive approximate disentangling layers and compresses the residual MPS with a singular-value cutoff of $10^{-12}$ and a maximum bond dimension $\chi_{\max}=64$. This $\chi_{\max}$ is a truncation parameter of the benchmark, fixed for every molecule, and not the bond dimension 250 of the target states. We measure the squared overlap by contracting the compiled circuit with the target MPS.

\paragraph{Truncation.}
Doubling $\chi_{\max}$ to 128 does not change the benchmark. On twenty molecules sampled from \dmrgtest, the molecule-paired difference at four layers is $-0.0010\pm0.0012$ (standard error, SE), with ten of the twenty molecules improving. At two and three layers, it is $+0.0005\pm0.0013$ and $-0.0006\pm0.0013$. The $95\%$ interval at four layers is $[-0.0035, +0.0016]$, well below the $0.0174$ margin in Tab.~\ref{tab:per_molecule_qm9}.

\paragraph{Randomness.}
The compiler completes each isometry to a unitary with an unseeded uniform draw for its null columns, so two compilations of the same molecule differ. The first layer acts on the all-zero state and does not depend on the draw, and the two $\chi_{\max}$ runs agree there to every digit. The later layers are extracted from residuals that depend on the draw. From the paired spread of $0.0055$ between the two runs, one compilation varies by at most about $0.0039$ per molecule and by $0.0004$ in a mean over 100 molecules. The per-molecule spread of the brickwall's paired lead over the benchmark is $0.0261$, nearly seven times larger. The margins of $0.0174$ and $0.0118$ in Tab.~\ref{tab:per_molecule_qm9} are an order of magnitude above $0.0004$.

\begin{figure*}[!t]
\centering
\includegraphics[width=\textwidth]{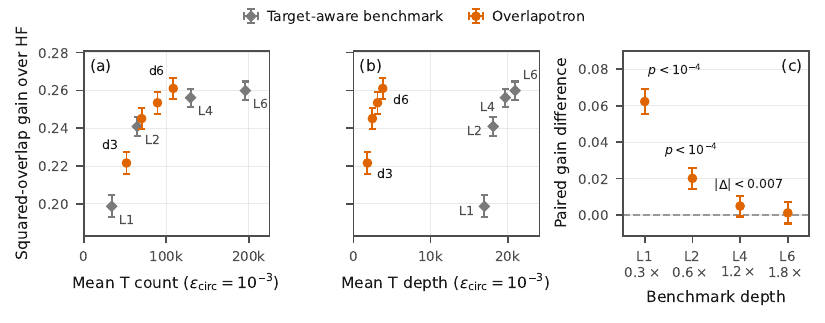}
\caption{The target-aware benchmark on \dmrgtest. (a, b) Gain in squared overlap over Hartree--Fock (HF) against (a) T count and (b) T depth, for the benchmark at one, two, four, and six layers (L1 to L6) and for the brickwall, Overlapotron in the legend, trained on \dmrgdata at depths three to six (d3 to d6). T costs use one synthesis budget of $10^{-3}$ per circuit, with each benchmark one-qubit unitary synthesized as one rotation (App.~\ref{app:resources}). Error bars are standard errors over the 100 molecules. (c) Molecule-paired difference between the depth-six brickwall and the benchmark at each layer count, with $95\%$ confidence intervals. The dashed line is zero. The lower tick row gives the benchmark T count relative to the depth-six brickwall.}
\label{fig:benchmark_layers}
\end{figure*}

\paragraph{Layer count.}
The main text reports the benchmark at four layers so that Fig.~\ref{fig:overview} carries one benchmark curve. A reference chosen by where our model stops leading would make the comparison circular, so we report the full sweep here. Table~\ref{tab:qm9_arms} reports one to eight layers, and Fig.~\ref{fig:benchmark_layers} plots one, two, four, and six. The benchmark is not converged at eight layers. Its mean gain over Hartree--Fock rises by $0.042$ from one layer to two, by $0.011$ to three, by $0.004$ to four, and then by $0.002$, $0.0015$, $0.0011$, and $0.0009$ through eight. Each step is significant in a molecule-paired test, because consecutive layers are scored on the same molecules. Eight layers exceed four by $0.0057$ with a standard error of $0.0002$.

\paragraph{Ceiling.}
The increments decay geometrically with ratio $0.68$, so the extrapolated ceiling is $0.632$. The depth-six brickwall trained on all 25,877 training states reaches $0.642$. That model leads the eight-layer benchmark, and therefore every shallower one, by $0.0118$ ($95\%$ CI $[0.007, 0.017]$, $p=3\times10^{-5}$; Tab.~\ref{tab:per_molecule_qm9}).

\paragraph{Cost per layer.}
Each added layer costs $31{,}000$ to $35{,}000$ T gates but only about $600$ to $1{,}100$ stages on a critical path of $16{,}974$ stages at one layer, so the sweep runs almost horizontally in Fig.~\ref{fig:benchmark_layers}a and almost vertically in Fig.~\ref{fig:benchmark_layers}b. The brickwall T depth of $3{,}796$ is about a fifth of the one-layer benchmark, and its T count of $108{,}402$ lies between the three- and four-layer benchmark (Tab.~\ref{tab:qm9_arms}). At eight layers, the benchmark T count is $264{,}446$, $2.4$ times the brickwall, at a lower overlap.

\paragraph{Hydrogen chains.}
On the chains, we compiled the benchmark at four, five, and six layers and compare at six, the depth of the brickwall. At six layers, it reaches $0.130$ on H$_{34}$ and $0.039$ on H$_{50}$, where the brickwall seed means are $0.506$ and $0.319$ (Tab.~\ref{tab:hchain_strict_test}). The step from five to six layers adds $+0.0022$ on H$_{34}$ and $+0.0009$ on H$_{50}$. At that rate, about $170$ and $310$ further layers would close the gaps, each with its T cost. At six layers, the benchmark already needs $4.0\times$ and $5.7\times$ the brickwall T depth on those chains, and that depth grows with both the chain length and the layer count. We quote the increment from five to six layers because the four-layer circuits come from a separate compilation and a separate random draw.

\begin{table}[!t]
\centering
\small
\caption{Squared overlap, gain over Hartree--Fock, and T costs on \dmrgtest for every benchmark layer count and every brickwall model. The three blocks give the benchmark at one to eight layers, the brickwall at depths three to six, and the depth-six brickwall trained on nested subsets of the QM7 training set. Circuit cost does not depend on the training set, so the costs in the last block repeat. Entries are means over the 100 molecules $\pm$ one standard error. The gain over Hartree--Fock has a standard error of about $0.006$ in every learned row, smaller than the overlap error, because the Hartree--Fock overlap varies across molecules and moves with the model overlap. T costs use one synthesis budget of $10^{-3}$ per circuit, and the benchmark costs synthesize each one-qubit unitary as one rotation (App.~\ref{app:resources}). Figure~\ref{fig:benchmark_layers} and Fig.~\ref{fig:overview}b--c plot these values.}
\label{tab:qm9_arms}
\begin{tabular}{lrrrr}
\toprule
Method & Squared overlap & Gain over HF & T count & T depth \\
\midrule
Hartree--Fock & $0.3683\pm0.0101$ & $0$ & $0$ & $0$ \\
\midrule
\multicolumn{5}{l}{Target-aware benchmark, by layer count} \\
L1 & $0.5671\pm0.0133$ & $+0.1988$ & $33{,}889\pm255$ & $16{,}974\pm128$ \\
L2 & $0.6092\pm0.0124$ & $+0.2410$ & $64{,}887\pm489$ & $18{,}109\pm134$ \\
L3 & $0.6204\pm0.0120$ & $+0.2521$ & $96{,}992\pm667$ & $18{,}993\pm125$ \\
L4 & $0.6245\pm0.0119$ & $+0.2562$ & $129{,}420\pm916$ & $19{,}696\pm131$ \\
L5 & $0.6267\pm0.0119$ & $+0.2584$ & $162{,}720\pm1{,}152$ & $20{,}394\pm133$ \\
L6 & $0.6282\pm0.0119$ & $+0.2599$ & $195{,}724\pm1{,}461$ & $20{,}969\pm143$ \\
L7 & $0.6293\pm0.0119$ & $+0.2610$ & $229{,}711\pm1{,}728$ & $21{,}590\pm145$ \\
L8 & $0.6302\pm0.0119$ & $+0.2619$ & $264{,}446\pm1{,}870$ & $22{,}228\pm137$ \\
\midrule
\multicolumn{5}{l}{Brickwall, by circuit depth, at 6,449 training states} \\
d3 & $0.5899\pm0.0125$ & $+0.2217$ & $51{,}849\pm400$ & $1{,}808\pm1$ \\
d4 & $0.6134\pm0.0124$ & $+0.2451$ & $70{,}158\pm537$ & $2{,}456\pm2$ \\
d5 & $0.6218\pm0.0123$ & $+0.2535$ & $89{,}350\pm688$ & $3{,}120.5\pm2.5$ \\
d6 & $0.6294\pm0.0122$ & $+0.2611$ & $108{,}402\pm824$ & $3{,}796\pm3$ \\
\midrule
\multicolumn{5}{l}{Brickwall at depth 6, by training states} \\
100 & $0.5506\pm0.0129$ & $+0.1823$ & $108{,}402\pm824$ & $3{,}796\pm3$ \\
500 & $0.5886\pm0.0125$ & $+0.2203$ & $108{,}402\pm824$ & $3{,}796\pm3$ \\
1,500 & $0.6103\pm0.0122$ & $+0.2421$ & $108{,}402\pm824$ & $3{,}796\pm3$ \\
3,000 & $0.6169\pm0.0124$ & $+0.2486$ & $108{,}402\pm824$ & $3{,}796\pm3$ \\
25,877 & $0.6419\pm0.0124$ & $+0.2736$ & $108{,}402\pm824$ & $3{,}796\pm3$ \\
\bottomrule
\end{tabular}

\end{table}

\section{Resource estimation}
\label{app:resources}
All T costs in the paper use one Clifford+T model, which assumes all-to-all connectivity and excludes routing, error correction, magic-state factory limits, and measurement repetitions.

\paragraph{Synthesis budget.}
Each circuit receives one synthesis budget $\epsilon_{\mathrm{circ}}=10^{-3}$, shared equally over its $N_{\mathrm{arb}}$ arbitrary rotations, so all are synthesized to precision $\delta=\epsilon_{\mathrm{circ}}/N_{\mathrm{arb}}$. A rotation costs
\begin{equation}
t(\delta)=\operatorname{round}\!\left(3.02\log_2(1/\delta)+0.77\right)
\label{eq:rotation_cost}
\end{equation}
T gates, an empirical fit to rotation-synthesis costs rather than a certified bound. We took this fit from the PyLIQTR source code (\url{https://doi.org/10.5281/zenodo.18154991}), which says that it was obtained by decomposing 1000 random angles to varying precisions. The T count is $N_{\mathrm{arb}}\,t(\delta)$. The T depth is the number of serial rotation stages times $t(\delta)$ of Eq.~\eqref{eq:rotation_cost}. A scheduler finds the stages by keeping one clock per qubit, and each CNOT synchronizes only its two qubits. Because $t(\delta)$ grows with $\log N_{\mathrm{arb}}$, the brickwall T depth grows slowly with molecule size, and its standard error in Tab.~\ref{tab:qm9_arms} is not zero.

\paragraph{Brickwall bond gate.}
In the qubit encoding, the two Givens generators of Eq.~\eqref{eq:brickwall} are sums of two Pauli words each, on disjoint qubits, so they run in parallel. The pair-hopping and spin-exchange generators are sums of the same eight commuting weight-four Pauli words, with orthogonal coefficient vectors. Therefore $e^{\theta_3A_3}e^{\theta_4A_4}=e^{\theta_3A_3+\theta_4A_4}$ exactly, and the two rotations compile together into eight Pauli rotations. One bond gate thus costs 12 arbitrary rotations in 10 serial stages, where a separate compilation of the four rotations costs 20 rotations in 18 stages. We checked the fused compilation numerically. Over 1,000 random angle sets, the largest operator-norm difference between the fused and separate bond gates is $1.4\times10^{-14}$. Over twelve whole circuits of 8 to 10 orbitals at depths three to six, the largest difference between the prepared states is $3\times10^{-13}$. Every reported brickwall cost uses the fused compilation.

\paragraph{UCCSD and CEO.}
Both families compile to eight Pauli rotations on each four-qubit support that carries a double excitation. The additional CEO channels of App.~\ref{app:model} change only the coefficients of these fixed rotations, not their number. The two families therefore have equal T counts. CEO has the lower T depth because its short excitation circuits allow more parallel work.

\paragraph{Target-aware benchmark.}
On \svdata, we transpile each compiled benchmark circuit at Qiskit optimization level 3 to the gate set $\{\mathrm{CX},R_Z,\sqrt{X},X\}$, synthesize each maximal run of one-qubit gates as one rotation (see below), and cost the result. On \dmrgtest and the hydrogen chains, no compiled circuits were saved, so we cost the benchmark from gate-count formulas. Charging each generic one-qubit unitary as three $R_Z$ rotations gives
\begin{equation}
N_{\mathrm{arb}}=(12q-9)+(L-1)(9q-9),\qquad \text{stages}=5q-2+10(L-1),
\label{eq:benchmark_cost}
\end{equation}
for $q=2N$ qubits and $L$ layers. The formula of Eq.~\eqref{eq:benchmark_cost} overstates the compiled cost. On the 300 \svdata records, the compiled circuits have $0.67$, $0.87$, $0.91$, and $0.93$ of the formula's arbitrary rotations at one to four layers, and $0.82$ to $0.97$ of its stages. At four layers, the compiled scale would raise the brickwall-to-benchmark T-count ratio on \dmrgtest from $0.43$ to about $0.47$. The T-depth ratio would change by a similar small amount.

\paragraph{Benchmark with direct one-qubit synthesis.}
The \dmrgtest and hydrogen-chain benchmark costs of Eq.~\eqref{eq:benchmark_cost} charge each generic one-qubit unitary as three $R_Z$ rotations. A compiler can instead synthesize each maximal run of one-qubit gates as one arbitrary rotation \citep{kliuchnikov2023shorter}. We treat that run as costing one $R_Z$ and a run that is exactly Clifford as free. This counting gives the most favorable benchmark cost under our budget, not a certified count. The same merge leaves the fused brickwall unchanged, because each of its rotations already stands alone between two CNOTs. Table~\ref{tab:ran_1q} compares both benchmark costs. On \svdata, they come from recompiled circuits. On \dmrgtest and the hydrogen chains, they come from the closed forms $N_{\mathrm{arb}}=(6q-5)+5(q-1)(L-1)$ and $3q-2+6(L-1)$ stages, which match 125 of 128 generic test circuits exactly. With direct synthesis, the benchmark at four layers needs about $1.2\times$ the brickwall T count on \dmrgtest, not $2.3\times$. However, its T depth stays about $5\times$ larger. At one and two layers, it needs fewer T gates than the depth-six brickwall, but it also reaches a lower overlap ($0.567$ and $0.609$, against $0.629$ for the depth-six brickwall trained on 6,449 states).

\begin{table}[h]
\centering
\small
\caption{Benchmark T costs with each one-qubit unitary charged as three $R_Z$ rotations or synthesized as one rotation. The main text uses the second pair of columns. All entries are means over the molecules or chains, under one synthesis budget of $10^{-3}$ per circuit. The brickwall costs do not change.}
\label{tab:ran_1q}
\begin{tabular}{llrrrr}
\toprule
& & \multicolumn{2}{c}{Three $R_Z$ per unitary} & \multicolumn{2}{c}{One rotation per unitary} \\
\cmidrule(lr){3-4}\cmidrule(lr){5-6}
Targets & Circuit & T count & T depth & T count & T depth \\
\midrule
\svdata & benchmark, L4 & $36{,}696$ & $6{,}802$ & $18{,}807$ & $3{,}880$ \\
& brickwall, depth 4 & $10{,}442$ & $2{,}148$ & $10{,}442$ & $2{,}148$ \\
\dmrgtest & benchmark, L1 & $71{,}308$ & $29{,}819$ & $33{,}889$ & $16{,}974$ \\
& benchmark, L4 & $250{,}101$ & $34{,}237$ & $129{,}420$ & $19{,}696$ \\
& benchmark, L8 & $502{,}423$ & $38{,}562$ & $264{,}446$ & $22{,}228$ \\
& brickwall, depth 6 & $108{,}402$ & $3{,}796$ & $108{,}402$ & $3{,}796$ \\
H$_{34}$--H$_{50}$ & benchmark, L6 & $321{,}421$ & $31{,}770$ & $167{,}508$ & $18{,}219$ \\
& brickwall, depth 6 & $92{,}484$ & $3{,}756$ & $92{,}484$ & $3{,}756$ \\
\bottomrule
\end{tabular}
\end{table}

\section{Why the brickwall angles need a new head}
\label{app:readout_ablation}
The brickwall head of Sec.~\ref{sec:heads} adds three components to the inherited pair readout of Eq.~\eqref{eq:pair_feature}: the chain propagation of Eq.~\eqref{eq:chain_gnn}, the orbital-interaction message $\mathbf{m}^{K}$ of Eq.~\eqref{eq:exchange_message} carried inside that loop, and the adjacent weight $\widetilde K_{i,i+1}$ appended to the pair in the readout (App.~\ref{app:model}).
With all three switched off, Eq.~\eqref{eq:bond_readout} reduces to Eq.~\eqref{eq:pair_feature} evaluated on the chain-adjacent pair $(i,i+1)$, the construction that the UCCSD and CEO heads use.
We call this construction the inherited readout and compare the two heads under one protocol.
The inherited readout keeps the layer embedding $e_\ell$, because a brickwall emits one angle per bond per circuit layer, and without it the $d$ layers would receive the same angle.
We remove the three components together. Without message-passing layers, nothing carries $\mathbf{m}^{K}$, whereas $\widetilde K_{i,i+1}$ enters the readout and would survive removal of the loop alone.
The three components hold $147{,}840$ of the head's $1{,}264{,}200$ parameters, or $12\%$.

\paragraph{Head and encoder ablations.}
Table~\ref{tab:ablation_three_seed} compares the heads with three training seeds per configuration (QM7-500, 500 QM7 training molecules, depth six, the same 716 validation molecules, validation Hartree--Fock overlap $0.223$) and separates two questions.
With the head fixed to the full brickwall head, replacing the M\=oLe embeddings by the Hartree--Fock MO coefficient matrix halves the gain over Hartree--Fock, and the simplest transferable predictor, that matrix with the inherited inner-product readout alone, gains $+0.001$.
With the encoder fixed to M\=oLe and the head features removed one at a time, chain propagation carries about $90\%$ of the gain. Without it, the head is within $0.001$ of the inherited readout.
The two exchange terms add $0.007$ (adjacent weight $\widetilde K_{i,i+1}$) and $0.015$ (in-loop message $\mathbf m^{K}$).
The message $\mathbf m^{K}$ is carried by the chain loop, so removing the loop removes it too.
Both the encoder and the new head are therefore needed.

\begin{table}[h]
\centering
\small
\caption{Encoder and head ablations at depth six on QM7-500, scored on the 716 validation molecules (squared Hartree--Fock overlap $0.223$). Entries are means over three training seeds $\pm$ the standard deviation of the seed means.}
\label{tab:ablation_three_seed}
\begin{tabular}{llr}
\toprule
Encoder input & Head & Squared overlap \\
\midrule
 M\=oLe (full model) & full brickwall head & $0.378\pm0.003$ \\
 HF MO coefficient matrix & full brickwall head & $0.300\pm0.002$ \\
 HF MO coefficient matrix & inner-product readout only & $0.224\pm{<}0.001$ \\
\midrule
 M\=oLe & without adjacent exchange weight $\widetilde K_{i,i+1}$ & $0.371\pm0.002$ \\
 M\=oLe & without in-loop exchange message $\mathbf m^{K}$ & $0.363\pm0.004$ \\
 M\=oLe & without chain propagation (removes $\mathbf m^{K}$ too) & $0.238\pm0.002$ \\
 M\=oLe & inherited readout (all three removed) & $0.237\pm0.001$ \\
\bottomrule
\end{tabular}
\end{table}

\section{Per-molecule analysis}
\label{app:per_molecule}
\label{app:per_molecule_qm9}
This appendix breaks down the results on the 100 \dmrgtest molecules. For molecule $j$, the gain $g_j$ is its squared overlap (Eq.~\eqref{eq:overlap}) minus its Hartree--Fock overlap, averaged over a model's three training seeds before any mean is taken, so the standard errors describe the spread over molecules only. The 100 molecules are four to six isomers per formula for 20 formulas, and isomers of one formula can be correlated. We therefore also cluster by formula ($G=20$). Table~\ref{tab:per_molecule_qm9} gives the paired differences that the comparison of Sec.~\ref{sec:mps_results} rests on. Formula clustering widens their standard errors by a factor of $1.3$ to $1.6$. The depth-six brickwall trained on more geometries stays ahead of the benchmark at four and at eight layers. However, the depth-six brickwall on one geometry per molecule is not distinguishable from the benchmark at four layers under formula clustering, and only marginally so at three. Every step of the training-set sweep stays significant.
The three training seeds of the model trained on all 25,877 states give gains of $0.274$, $0.272$, and $0.275$ individually, and its lead over the eight-layer benchmark is significant with the three seeds averaged ($p=3\times10^{-5}$).

\begin{table}[h]
\centering
\small
\caption{Molecule-paired differences in gain over Hartree--Fock on the 100 \dmrgtest molecules, with $95\%$ intervals from the standard error (SE) over the molecules and from the SE clustered by molecular formula ($G=20$). Intervals are mean $\pm1.96\,$SE. The depth-six brickwall (d6) is trained on 6,449 states or on all 25,877 (more geometries), and L3, L4, and L8 are benchmark layers. Each model is three training runs differing only in their seed, averaged molecule by molecule.}
\label{tab:per_molecule_qm9}
\begin{tabular}{lrrr}
\toprule
Paired difference in gain & Mean & $95\%$ CI & $95\%$ CI, formula \\
\midrule
d6, more geometries $-$ benchmark L4 & $+0.0174$ & $[+0.0123, +0.0226]$ & $[+0.0106, +0.0243]$ \\
d6, more geometries $-$ benchmark L8 & $+0.0118$ & $[+0.0065, +0.0170]$ & $[+0.0048, +0.0187]$ \\
d6, 6,449 states $-$ benchmark L3 & $+0.0090$ & $[+0.0034, +0.0146]$ & $[+0.0002, +0.0178]$ \\
d6, 6,449 states $-$ benchmark L4 & $+0.0049$ & $[-0.0008, +0.0106]$ & $[-0.0040, +0.0138]$ \\
\bottomrule
\end{tabular}
\end{table}

\paragraph{No failures below Hartree--Fock.}
No model and no benchmark condition falls below Hartree--Fock on any \dmrgtest molecule. With $p$ the squared overlap, the mean $1/p$ is $2.93$ for Hartree--Fock, $1.68$ for the depth-six brickwall trained on 6,449 states, $1.63$ for the one trained on all 25,877 states, and $1.67$ and $1.65$ for the benchmark at four and eight layers. Unlike the \svdata set, this set has no rare near-zero overlap, so the mean $1/p$ tracks the mean overlap.

\begin{figure}[h]
\centering
\includegraphics[width=\textwidth]{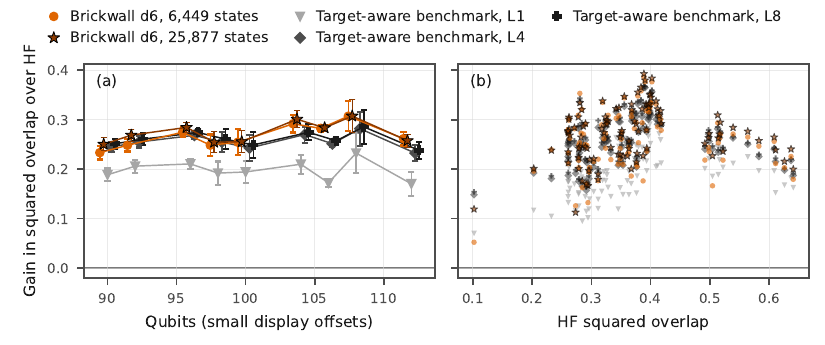}
\caption{Gain over Hartree--Fock on the 100 \dmrgtest molecules. (a) Mean gain by qubit count, with one standard error over molecules. Lines join the markers of one model or layer count, and markers are shifted sideways to reduce overlap. (b) Gain of each molecule against its squared Hartree--Fock (HF) overlap. Circles and stars are the depth-six (d6) brickwall trained on 6,449 and on 25,877 states. The benchmark is shown at one (L1), four (L4), and eight (L8) layers. Each learned model is one training run.}
\label{fig:per_molecule_qm9}
\end{figure}

\paragraph{Qubit count and correlation strength.}
The gain does not fall with active-space size (Fig.~\ref{fig:per_molecule_qm9}). Over the qubit counts of the test set (90 to 112), the mean gain of the depth-six brickwall stays between $0.23$ and $0.31$, and it exceeds that of the benchmark at four layers in six of the nine qubit counts. The test set spans a narrow range of Hartree--Fock overlap, and 75 of the 100 molecules lie between $0.2$ and $0.4$. The one molecule below $0.2$, a C$_4$H$_9$N$_5$ isomer with Hartree--Fock overlap $0.10$, is the lowest-overlap record for every method. On this molecule, the depth-six brickwall reaches an overlap of $0.15$, the model trained on more geometries $0.22$, and the benchmark at eight layers $0.26$. This case agrees with the state-vector result of Sec.~\ref{sec:limitations} that the brickwall gains least where the Hartree--Fock state is weakest.

\section{Additional experiments}
\label{app:additional}
Unless stated otherwise in this appendix, the model is the depth-six brickwall trained on all 25,877 QM7 states, overlaps are squared overlaps with the DMRG (or exact) target, and learned entries average three training seeds molecule by molecule.

\subsection{Overlaps converge with the target bond dimension}
\label{app:chi}
We regenerated the targets of all 100 \dmrgtest molecules at bond dimensions $\chi=500$ and $1000$ (same geometries and active spaces, $SU(2)$ DMRG) and re-scored the same checkpoints without retraining (Tab.~\ref{tab:chi_convergence}).
The model overlap changes by $-0.0066$ from $\chi=250$ to $500$ and by $-0.0037$ from $500$ to $1000$, so the targets are converging, and the gain over Hartree--Fock moves from $0.274$ to $0.271$ and $0.269$.
The ranking of all methods, the model and the benchmark at every layer count of Tab.~\ref{tab:qm9_arms}, is identical at $\chi=250$ and $\chi=500$.

\begin{table}[h]
\centering
\small
\caption{Squared overlap with the \dmrgtest targets at three bond dimensions $\chi$. Model entries are means of three training seeds, averaged molecule by molecule, and $\pm$ is one standard error over the 100 molecules. The last column is the benchmark at eight layers, which was not evaluated at $\chi=1000$.}
\label{tab:chi_convergence}
\begin{tabular}{rrrrr}
\toprule
 $\chi$ & Hartree--Fock & Model & Gain over HF & Benchmark, L8 \\
\midrule
 250 & $0.368$ & $0.642$ & $0.274\pm0.006$ & $0.630$ \\
 500 & $0.365$ & $0.635$ & $0.271\pm0.006$ & $0.623$ \\
 1000 & $0.363$ & $0.632$ & $0.269\pm0.006$ & --- \\
\bottomrule
\end{tabular}
\end{table}

\subsection{Predictions reach most of the per-molecule ceiling}
\label{app:ceiling}
\paragraph{Ceiling within the Ansatz.}
To measure how much a perfect predictor could gain within the depth-six brickwall, we optimized its angles directly against the targets of the 100 \dmrgtest molecules, one molecule at a time, with no encoder.
We ran L-BFGS from the Hartree--Fock state (all angles zero) and from the prediction of the seed-42 model, and take the better of the two as the per-molecule optimum.
The means $\pm$ one standard error are $0.368\pm0.010$ for Hartree--Fock, $0.642\pm0.012$ for the zero-shot prediction (the three-seed mean), and $0.709\pm0.010$ for the optimum.
Per molecule, the prediction reaches $89.9\pm0.7\%$ of the optimum and $80\pm1\%$ of its gain over Hartree--Fock, without the target.

\paragraph{Refinement from the prediction.}
In our setting, there is no target at deployment. When one is available, the prediction is a good starting point for target-aware optimization.
Started from the predicted angles, L-BFGS reaches $90\%$ and $95\%$ of the per-molecule optimum in $35$ and $185$ iterations on average. Started from Hartree--Fock, it needs $128$ and $331$. Within the iteration budget, both starts reach $99\%$ on a similar number of molecules (84 and 86 of 100).

\paragraph{Comparison at matched T count.}
On the same 100 molecules, we compare the brickwall with the benchmark at an equal T count, refining both per molecule.
This comparison uses a per-rotation cost model, not the per-circuit budget of App.~\ref{app:resources}. Every arbitrary rotation is synthesized to precision $10^{-4}$ at 41 T gates, Cliffords are free, and the T depth counts serial rotation stages with each CNOT synchronizing its two qubits.
The depth-six brickwall, in the fused construction of App.~\ref{app:resources}, then costs $70{,}228$ T gates on average at a T depth of $2{,}460$, and the benchmark compiled at two layers costs about the same, $71.9$k T gates.
At that T count, the zero-shot prediction exceeds the compiled two-layer benchmark by $+0.033\pm0.003$ ($0.642$ against $0.609$; higher on 91 of 100 molecules), and it matches the refined two-layer benchmark ($0.647$; $-0.005\pm0.003$), which costs $14\%$ more T gates.
We then refine both circuits against each target.
Refined by L-BFGS from Hartree--Fock, the brickwall reaches $0.706$. The two-layer benchmark, refined by an $SU(4)$ correction per two-qubit gate optimized from the compiled circuit, reaches $0.647$.
The refined brickwall leads by $+0.059\pm0.002$ (99 of 100 molecules) at one eighth of the T depth.
Every refined benchmark gate becomes a general $SU(4)$, which raises its T count.

\subsection{Strongly correlated systems}
\label{app:strong}
\begin{figure}[h]
\centering
\includegraphics[width=\textwidth]{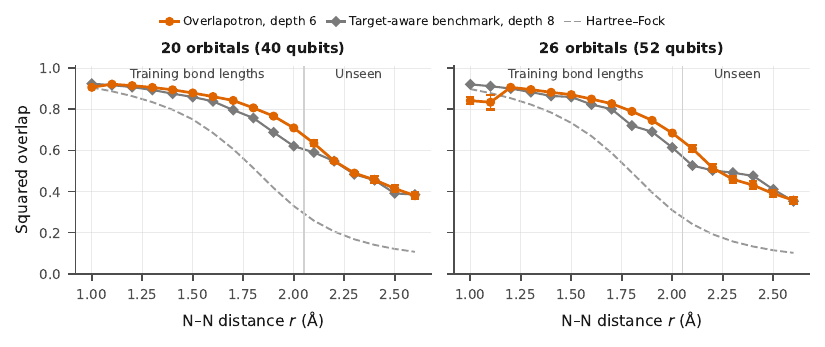}
\caption{Zero-shot squared overlaps for N$_2$/def2-SVP against the bond length $r$ on the 20-orbital (left) and 26-orbital (right) active spaces, which were not seen in training. The model was trained on 8-, 12-, and 16-orbital spaces at $r\le2.0$~\AA{} only, so bond lengths right of the divider are unseen as well. Overlapotron points are means of three seeds with their standard error. Diamonds are the target-aware benchmark at eight layers, and the dashed line is Hartree--Fock. The targets are $SU(2)$ DMRG states at $\chi=500$.}
\label{fig:n2_transfer}
\end{figure}

\paragraph{N$_2$ dissociation.}
N$_2$ tests a different basis and transfer across active-space size and bond length together.
We built def2-SVP active spaces of 8, 12, and 16 orbitals at bond lengths $r=1.0$--$2.0$~\AA{} for training and of 20 and 26 orbitals (40 and 52 qubits) at $r=1.0$--$2.6$~\AA{} for testing, with $SU(2)$ DMRG singlet targets at $\chi=500$.
The depth-six brickwall is trained on the small spaces only and evaluated zero-shot on the large ones.
At $r=2.1$--$2.6$~\AA, neither the active space nor the bond length was seen in training (Fig.~\ref{fig:n2_transfer}).
At these bond lengths, the model reaches about three times the Hartree--Fock overlap and matches the eight-layer target-aware benchmark, which compiles each target directly.

\paragraph{Low-Hartree--Fock QM9 molecules.}
\dmrgtest holds only one molecule with squared Hartree--Fock overlap below $0.2$.
We therefore generated 25 QM9 molecules of 90 to 108 qubits, deformed until the squared Hartree--Fock overlap fell to $0.01$--$0.2$ (mean $0.089$).
The model, trained only on QM7 states with Hartree--Fock overlap amplitude of at least $0.20$ (Sec.~\ref{sec:datasets}), raises the overlap above Hartree--Fock on all 25 molecules, to $2.3$ times the mean Hartree--Fock overlap, and is on par with the two-layer benchmark (Tab.~\ref{tab:lowhf_qm9}).
The eight-layer benchmark, which compiles every target separately, remains ahead in this regime by $0.034\pm0.013$.
Large datasets in the low-overlap regime, many chemically diverse molecules whose Hartree--Fock overlap is small, do not exist at these sizes. Building them is a necessary next step in this direction.

\begin{table}[h]
\centering
\small
\caption{Zero-shot squared overlap on 25 QM9 molecules with squared Hartree--Fock (HF) overlap $0.01$--$0.2$, for HF, the model, and the benchmark at one (L1), two (L2), and eight (L8) layers. Model entries are means of three seeds, averaged molecule by molecule, and $\pm$ is one standard error over the 25 molecules. The second row is the molecule-paired difference between the model and the benchmark at each layer count.}
\label{tab:lowhf_qm9}
\setlength{\tabcolsep}{4pt}
\begin{tabular}{lrrrrr}
\toprule
& HF & Model & Benchmark, L1 & L2 & L8 \\
\midrule
 Overlap & $0.089\pm0.012$ & $0.205\pm0.029$ & $0.152\pm0.019$ & $0.202\pm0.024$ & $0.238\pm0.028$ \\
 Model $-$ bench.\  & & & $+0.052\pm0.014$ & $+0.003\pm0.013$ & $-0.034\pm0.013$ \\
\bottomrule
\end{tabular}
\end{table}

\section{Training details and per-chain overlaps}
\label{app:training}
All reported models use the four-layer equivariant MO encoder with representations $64\!\times\!0e\oplus64\!\times\!1o\oplus64\!\times\!2e$, a $576\!\times\!0e$ scalar hidden representation, attention latent representations $32\!\times\!0e\oplus32\!\times\!1o\oplus32\!\times\!2e$, a radial cutoff of $4.0$~\AA, and eight average neighbors.  The dense UCCSD and CEO heads use the same $32\!\times\!0e\oplus32\!\times\!1o\oplus32\!\times\!2e$ latent pair representations.  The molecular brickwall head uses three chain graph-neural-network layers, a 16-unit residual multilayer perceptron, an eight-dimensional layer embedding, untied circuit layers, and circular angle parameterization.  We train matched molecular models at brickwall depths three, four, five, and six.  The hydrogen-chain brickwall models use one chain graph-neural-network layer and the same depths three through six. Only depth six is repeated across three optimization seeds, and only that depth is reported.

We minimize $1-\langle\mathcal O_\theta\rangle$ with AdamW in double-precision complex simulation.  The run configurations are summarized in Tab.~\ref{tab:training_hyperparameters}. The epoch counts are upper bounds because validation-based early stopping is used where indicated.  On \svdata, one epoch is 1,024 batches. The learning rate is halved after 36 validation epochs without an absolute loss improvement of $10^{-4}$, and training stops after 84 such epochs.  For the QM7 DMRG-MPS depth comparison, the learning rate is halved after five validation epochs without an absolute loss improvement of $10^{-4}$, down to $10^{-6}$, and training stops after 15 such epochs.  The hydrogen-chain scheduler uses the same factor and threshold with patience 40, and early stopping patience 150.  Reported seed studies vary only the optimization seed while holding the data split fixed.

\begin{table}[h]
\centering
\footnotesize
\caption{Optimization hyperparameters for the reported experiment families.  Every run uses a reduce-on-plateau schedule with early stopping on the validation loss. LR is the learning rate, and the validation column gives the held-out records or molecules used for checkpoint selection.}
\label{tab:training_hyperparameters}
\setlength{\tabcolsep}{4pt}
\begin{tabular}{lrrrr}
\toprule
Setting & Batch & Initial LR & Epoch cap & Validation \\
\midrule
\svdata, UCCSD, CEO, brickwall d4 & 4 & $10^{-3}$ & 700 & 300 records \\
Hydrogen-chain brickwall & 1 & $10^{-2}$ & 3000 & H$_{26}$, H$_{30}$ \\
\dmrgdata, depths 3--6 & 4 & $10^{-3}$ & 80 & 716 \\
\dmrgdata subsets, 100--3,000 molecules & 4 & $10^{-3}$ & 150--300 & 716 \\
All 25,877 states, depth 6 & 4 & $10^{-3}$ & 80 & 716 \\
\bottomrule
\end{tabular}
\end{table}

Table~\ref{tab:hchain_strict_test} lists the per-chain squared overlaps behind Fig.~\ref{fig:hchain_strict_test}.

\begin{table}[h]
\centering
\small
\caption{Squared overlap with the bond-dimension-500 DMRG target on the strictly held-out hydrogen chains, at brickwall depth six.  The three seeds differ only in optimization, and the data split is fixed. The standard error of the mean (SEM) is taken over the three seed-level values.  Overlapotron checkpoints are selected only by mean overlap on H$_{26}$ and H$_{30}$, while the target-aware benchmark is compiled from each target MPS at $\chi_{\max}=64$ and at the same depth.  The last column is the ratio of the seed mean to the benchmark.}
\label{tab:hchain_strict_test}
\begin{tabular}{lrrrrrrr}
\toprule
& & \multicolumn{4}{c}{Overlapotron, $d=6$} & & \\
\cmidrule(lr){3-6}
Chain & Hartree--Fock & seed 42 & seed 43 & seed 44 & mean $\pm$ SEM & Benchmark & Ratio \\
\midrule
H$_{34}$ & $2.01\times10^{-5}$ & 0.5398 & 0.4816 & 0.4952 & $0.5055\pm0.0176$ & 0.1299 & $3.9\times$ \\
H$_{38}$ & $5.43\times10^{-6}$ & 0.4887 & 0.4293 & 0.4429 & $0.4536\pm0.0180$ & 0.0965 & $4.7\times$ \\
H$_{42}$ & $1.45\times10^{-6}$ & 0.4403 & 0.3801 & 0.3938 & $0.4047\pm0.0182$ & 0.0725 & $5.6\times$ \\
H$_{46}$ & $3.82\times10^{-7}$ & 0.3939 & 0.3342 & 0.3476 & $0.3586\pm0.0181$ & 0.0525 & $6.8\times$ \\
H$_{50}$ & $1.01\times10^{-7}$ & 0.3533 & 0.2947 & 0.3077 & $0.3186\pm0.0178$ & 0.0389 & $8.2\times$ \\
\midrule
Mean & --- & 0.4432 & 0.3840 & 0.3974 & $0.4082\pm0.0179$ & 0.0781 & $5.2\times$ \\
\bottomrule
\end{tabular}
\end{table}

\end{document}